\documentclass{SciPost}

\hypersetup{
    colorlinks,
    linkcolor={red!50!black},
    citecolor={blue!50!black},
    urlcolor={blue!80!black}
}

\usepackage[bitstream-charter]{mathdesign}
\DeclareSymbolFont{usualmathcal}{OMS}{cmsy}{m}{n}
\DeclareSymbolFontAlphabet{\mathcal}{usualmathcal}

\fancypagestyle{SPstyle}{
\fancyhf{}
\lhead{\colorbox{scipostblue}{\bf \color{white} ~SciPost Physics Lecture Notes }}
\rhead{{\bf \color{scipostdeepblue} ~Submission }}

\fancyfoot[C]{\textbf{\thepage}}
}

\usepackage[T1]{fontenc}
\usepackage{microtype}          

\usepackage{amsthm}
\usepackage{mathtools}
\usepackage{bm}                          

\usepackage{graphicx}
\usepackage{booktabs}
\usepackage{array}

\usepackage[capitalise,nameinlink]{cleveref}

\newcommand{\hscal}[2]{\left(#1,#2\right)_{\mathrm{HS}}}

\DeclareMathOperator{\tr}{Tr}
\DeclareMathOperator{\Span}{Span}
\DeclareMathOperator{\dom}{Dom}
\DeclareMathOperator{\Sp}{sp}
\DeclareMathOperator{\supp}{supp}
\DeclareMathOperator{\alg}{Alg}

\theoremstyle{plain}

\newtheorem{theorem}{Theorem}[section]
\newtheorem{lemma}[theorem]{Lemma}
\newtheorem{proposition}[theorem]{Proposition}
\newtheorem{corollary}[theorem]{Corollary}

\theoremstyle{definition}

\newtheorem{definition}[theorem]{Definition}

\begin{document}

\pagestyle{SPstyle}

\title{Tutorial: Relaxation Theory of Quantum Dynamical Semigroups}

\author{
Giovanni Di Meglio\thanks{\texttt{giodime@outlook.com}}
\and
Susana F. Huelga\thanks{\texttt{susana.huelga@uni-ulm.de}}
}

\date{
Institut für Theoretische Physik, Universität Ulm\\
Center for Integrated Quantum Science and Technology (IQST), Ulm University\\[1em]
\today
}

\maketitle

\begin{abstract}
We present a self-contained tutorial on
the theory of relaxation for quantum dynamical semigroups, aimed at graduate students and researchers entering the field of open quantum systems. Starting from a general description of the spectrum of positive maps, we progressively specialize to the relevant case of quantum dynamical semigroups, i.e. evolution maps given by a Gorini-Kossakowski-Lindblad-Sudarshan master equation. In particular, we discuss in detail the conditions for uniqueness of the steady state, and the related property of relaxation. The main theory is described in a self-contained manner, with several key results complemented by explicit examples. Finally, we examine additional topics and open problems in the field.
\end{abstract}

\tableofcontents

\section{\label{sec:intro}Introduction}

The theory of \emph{open quantum systems} represents one of the main developments of quantum mechanics over the last decades. Its object of analysis is represented by those systems that cannot be regarded as fully isolated, but in contrast they interact with some additional (quantum or classical) systems, which we generally call the \emph{environment}, responsible for noisy, dissipative  effects.

In the presence of interactions with the environment, the \emph{Liouville-von Neumann equation} for the system's density matrix evolution is replaced by more general \emph{quantum master equations}, introducing suitable terms that can account for the novel irreversible, non-unitary effects. A prominent example is the celebrated \emph{Gorini-Kossakowski-Lindblad-Sudarshan} (GKLS) master equation  (\cite{Gorini1976, Lindblad1976}), which represents an essential and ubiquitous tool for the description of a wide range of phenomena in quantum optics and quantum many-body systems.

When a system is closed, the solution of the Liouville-von Neumann equation is easily determined by the evolution of population and coherence operators relative to the Hamiltonian eigenbasis, with the former remaining constant and the latter oscillating indefinitely for arbitrary times.

On the other hand, the presence of dissipative contributions to the dynamics, such as the ones contained in the GKLS master equation, drastically modifies this picture, introducing exponentially contracting factors that can induce decoherence and modify populations. This in turn affects the long-time dynamics, generally leading the evolution towards a preferred set of states, which is a clear hallmark of irreversibility. Therefore, it is natural to ask if and under which conditions the dynamics of an open system always converges to a given \emph{stationary state}, regardless of the initial state preparation, a property called \emph{relaxation}. This condition, which is routinely observed in classical macroscopic systems as thermalization, appears to be less trivially realized in the quantum realm.

The analysis of the relaxation properties of quantum dynamical semigroups (namely, evolutions given by the GKLS master equation) can be traced back to the first papers in the '70s  (\cite{Davies1969, Davies1970,Spohn1976, Spohn1977, Evans1977, Evans1978, Frigerio1977, Frigerio1978, Spohn1980}). These fundamental results introduced core notions, such as those of irreducibility and invariant subspaces, as well as some widely used criteria for relaxation.

Following these seminal works, further studies addressed weaker conditions of convergence for quantum Markov semigroups, mostly towards full-rank steady states (\cite{Fagnola2001, FagnolaRebolledo2002, FagnolaRebolledo2003, FagnolaRebolledo2006, FagnolaRebolledo2008, Umanita2006, Agredo2014, Deschamps2016}), and more generally ergodic properties of quantum channels (\cite{Burgarth2007, Burgarth2013}).

Additional analyses of the geometrical structures of the GKLS generators aimed to address the characterization of multiple steady states and related symmetries of the generator (\cite{Baumgartner2007, Baumgartner2008, Baumgartner2012, Schirmer2010, Albert2014, Albert2019, Amato2023, Amato2024, Amato2026}).

Finally, more recent works explored others sufficient conditions for relaxation (\cite{Yoshida2024, ZhangY2024}).

Recent years have also seen the flourishing of several applications.
Examples of such applications include \emph{quantum reservoir engineering}, namely the ability to suitably engineer environments 
able to drive a system towards a desired state (\cite{Poyatos1996,Kraus, PH_1, PH_2, Verstraete2009, Ticozzi2010}), the study of \emph{quantum heat engines}, with their potential advantages over the classical counterparts (\cite{Alicki1976, Rezek2006, Kosloff2014, Rossnagel2014, Binder}), and the theory of \emph{dissipative quantum phase transitions} (\cite{Diehl2008, Diehl2010, Fink2017, Minganti2018, BarthelZhang2022}).

A theoretical understanding of this wide range of phenomena requires familiarity with the structure properties of GKLS generators and their implications for the long-time dynamics. While excellent resources are available in the literature
(see for instance Refs. \cite{Wolf2012, Hamazaki2026}), many relevant results are formulated using mathematical concepts and techniques that are not necessarily part of the standard training of physicists. 

Our motivation is therefore primarily pedagogical: to bridge the gap between mathematically oriented literature and physically motivated applications by providing an accessible account of the theory of relaxation.

The present tutorial is primarily intended for graduate students in physics and researchers wishing to acquire a working knowledge of the theory of relaxation in
open quantum systems. Familiarity with the basic formalism of quantum mechanics and elementary linear algebra is assumed, whereas no specialized background in operator
algebra theory is required. Our emphasis is on developing the necessary mathematical tools to understand and apply the principal relaxation criteria for quantum dynamical semigroups, providing detailed derivations and illustrating their physical implications
through explicit examples, rather than aiming at an exhaustive account of the long-time dynamics of open quantum systems.

The content of our tutorial is summarized as follows.
After a quick review on the necessary mathematical tools in Section \ref{sec_prelim}, we introduce the general properties of the spectrum of positive and completely positive maps, progressively shifting our focus towards continuous evolutions given by the solution of GKLS master equations. We discuss the connection between the aforementioned spectral properties, and the important notions of irreducibility, ergodicity, and relaxation. The main theorems providing necessary and/or sufficient conditions for relaxations are analyzed. These results are further characterized via several examples in Section \ref{sec_examples}.
Finally, we draw our conclusions, offering future perspectives in the field.

\paragraph{Note added:}
The present tutorial originated from the doctoral thesis of G. Di Meglio, defended on August 31, 2026. During the final stages of preparation of this manuscript, an extensive review of the long-time dynamics of open quantum systems by Amato et al. appeared on the arXiv (\cite{Amato2026review}). We refer the interested readers to this complementary account, which covers a broader range of topics and applications.

\section{\label{sec_prelim}Preliminaries}

In this section, we will provide a summary of the necessary mathematical tools, including a brief introduction to the fundamental concepts of quantum states and channels.  General references for Section \ref{sec_mathtools} are, for instance, Refs. \cite{ReedSimon1980, Bhatia1997}, whereas we refer to Refs. \cite{nielsen2010, Rivas2012} for Sections \ref{sec_channels} and \ref{sec_maps}.

\subsection{\label{sec_mathtools}Mathematical tools}

Let $\mathscr{H}$ be a separable complex Hilbert space, we denote the set of linear operators on $\mathscr{H}$ with $\mathscr{L}(\mathscr{H})=\{ a: \dom(a)\subseteq\mathscr{H}\rightarrow\mathscr{H}|  \text{\space $a$ \space linear } \}$, where  
$\dom(a)=\{|\psi\rangle\in\mathscr{H} | \text{ \space} ||a(\psi)||_{H}<\infty \}$ denotes the domain, and $||\cdot||_{H}$ is the norm on the Hilbert space. Additionally, it is possible to define a norm inherited from $||\cdot||_{H}$, as 
\begin{equation}
\label{op_norm_onH}
||a||=\sup\limits_{\psi\neq 0}\frac{||a(\psi)||_H}{||\psi||_H}=\sup\limits_{||\psi||_H\le 1} ||a(\psi)||_H.
\end{equation}
We say that the operator is bounded if such a norm exists, namely $||a||<\infty$.
The identity operator onto a space $\mathscr{H}$ is denoted with $1_H$.
Given an element $a\in\mathscr{L}(\mathscr{H})$, we indicate with $a^{\dagger}$ its adjoint element with respect to the scalar product in $\mathscr{H}$. Notice that, in infinite dimension the condition of self-adjointness requires also that $\dom(a)=\dom(a^{\dagger})$. The subset of self-adjoint operators will be indicated with $\mathscr{S}\subset \mathscr{L}(\mathscr{H})$. 

The spectrum of an operator is the set $\Sp(a)=\{z\in\mathbb{C}| \nexists (z 1_H -a)^{-1}\}$, whereas the so-called point spectrum is defined as $\{z\in\mathbb{C}| \ker(z 1_H -a)\neq\{0\}\}$. The latter notion implies the existence of eigenvectors, whereas the former encompasses more general situations as for instance the case of continuous spectra. For finite-dimensional spaces, the two notions are equivalent and we simply refer to spectrum without any ambiguity.

Moreover, we say that $a\in\mathscr{S}$ is positive if $\Sp(a)\subseteq \mathbb{R}^+_0$ and denote it with $a\ge 0$, whereas $\mathscr{S}^+$ indicates the set of positive elements. The notion of positivity allows us to introduce a \emph{partial ordering}, namely, we say that $a\ge b$ if $a-b\ge 0$.

As anticipated, one can equip the vector space $\mathscr{L}(\mathscr{H})$ with a given norm.
Depending on the problem under analysis it is useful to consider different types of norm,  such as the important class of Schatten $p$-norms
\begin{equation}
||a||_p=\tr(|a|^p)^{1/p},
\end{equation}
for $p=1,2,...,\infty$, where $|a|=\sqrt{a^{\dagger} a}$.  In particular, the tuple 
\begin{equation}
S_p(\mathscr{H})=(\mathscr{L}(\mathscr{H}),||\cdot||_p)\coloneqq \{a \in \mathscr{L}(\mathscr{H})|  \text{ \space} ||a||_p<\infty\}
\end{equation}
has an additional structure of Banach space, i.e. it is a complete space with respect to such a norm. 
The most relevant cases are:
\begin{enumerate}
    \item $p=1$, also called \emph{trace} or \emph{nuclear norm}; in the finite-dimensional case, if we denote by $\{s_1,...,s_d\}$ the  set of \emph{singular values} of $a$, then $ ||a||_1=\sum\limits_{j=1}^d s_j$.
    The corresponding Banach space is the space of trace-class operators $\mathscr{T}(\mathscr{H})\coloneqq\{ \sigma\in \mathscr{L}(\mathscr{H})| \text{ } ||\sigma||_1 <\infty\}$;
    \item $p=2$, which is the only $p$-norm induced by a scalar product, namely the Hilbert-Schmidt scalar product $\hscal{a}{b} =\tr(a^{\dagger} b)$; thus, in this case it is possible to provide an additional Hilbert space structure. In terms of the singular values, the expression is $||a||_2=\sqrt{\sum\limits_{j=1}^d s_j^2}$.
    \item $p=\infty$, which is called the \emph{operator} or \emph{spectral norm}; in finite dimension, it corresponds to the largest singular value, $||a||_{\infty}=\max\limits_{j=1,..,d}s_j$.
    The corresponding Banach space denotes the space  $\mathscr{B}(\mathscr{H})\coloneqq\{ X\in \mathscr{L}(\mathscr{H})| \text{ } ||X||_{\infty} <\infty\}$ of bounded linear operators; we observe that the operator norm is exactly equivalent to the norm introduced in Eq.\eqref{op_norm_onH}. In fact, utilizing the spectral decomposition $a^{\dagger}a=\sum\limits_{j=1}^d s_j^2|\varphi_j\rangle\langle \varphi_j|$, we get
    \begin{equation}
    ||a(\psi)||_H^2=\langle \psi|a^{\dagger}a|\psi\rangle\le \max\limits_{j=1,..,d}(s_j^2)||\psi||_H^2,
    \end{equation}
    with the equality exactly attained taking $|\psi\rangle$ as the eigenvector $|\varphi_j\rangle$ corresponding to the largest singular value.
\end{enumerate}

In arbitrary infinite-dimensional spaces, the distinction between norms matters a lot in the characterization of the resulting space. For instance, if we consider the Hilbert space $l^2(\mathbb{C})=\{(c_1,...,c_{\infty})\big| \sum\limits_{j=1}^{\infty}|c_j|^2<\infty\}$ of complex square-summable sequences, then the identity operator $1_H$ is neither trace-class nor Hilbert-Schmidt class, in that $||1_H||_p=\infty$ for $p=1,2$, but clearly $||1_H||_{\infty}=1$. Another simple instance is provided by the operator $A$ diagonal in the orthonormal basis $\{e_n\}_{n=1,...,\infty}$, such that $A(e_n)=\frac{1}{n}e_n$. In this case, $||A||_1=\infty$ due to the divergence of the harmonic series, whereas both $p=2, \infty$ norms are finite.
Nevertheless, due to the equivalence of all norms in finite-dimensional spaces, the choice of a given norm does not pose any particular restriction, hence we will not make any distinction between bounded or trace-class operators in such a context. Some important properties of the Schatten norms are (see for instance Refs. \cite{Bhatia1997, watrous2018} for a thorough discussion and proofs):
\begin{enumerate}
\item \emph{Unitary invariance}: $||U a V||_p=||a||_p$, for all $U, V$ unitaries;
\item \emph{Submultiplicativity}: $||ab||_p\le ||a||_{p} ||b||_p$, for all $p=1,...,\infty$;
\item \emph{Monotonicity}: $||a||_{\infty}\le ||a||_p\le ||a||_q\le ||a||_1$ for all $p,q$ such that $1\le q\le p\le \infty$;
\item \emph{Hölder inequality}: $|\tr(ab)|\le ||a||_p ||b||_q$, with $\frac{1}{p}+\frac{1}{q}=1$. In particular, for $p=q=2$ we recover the standard \emph{Cauchy-Schwarz inequality}, since $||a||_2=||a^{\dagger}||_2$;
\item \emph{Norm duality}: $||a||_p=\sup\limits_{b\neq 0}\frac{|\tr(ab)|}{||b||_q}=\sup\limits_{||b||_q =1}|\tr(ab)|$, for all $p,q$ such that $\frac{1}{p}+\frac{1}{q}=1$.
\end{enumerate}

The latter property has a deep consequence and requires some additional discussion. Let us consider the space $S_2(\mathscr{H})$, which is itself a Hilbert space equipped with the Hilbert-Schmidt scalar product. It is possible to introduce the set of continuous linear functionals, namely
\begin{equation}
S_2^*(\mathscr{H})=\{ f: S_2(\mathscr{H})\rightarrow \mathbb{C}| f \text{ linear and } \sup\limits_{||X||_2\le 1}|f(X)|<\infty\}.
\end{equation}
A notable result in the theory of Hilbert spaces states that, for every such functional $f$, there exists a unique element $Y\in S_2(\mathscr{H})$ such that $f(X)=(Y,X)_{\text{HS}}$ (\emph{Riesz representation theorem}). As a consequence, this result establishes an isomorphism between the so-called \emph{dual space} $S_2^*(\mathscr{H})$ and the space itself, namely $S_2^*(\mathscr{H})\cong S_2(\mathscr{H})$. 

The other Schatten spaces for $p\neq 2$ do not admit a scalar product and, thus, of the same result; however, it is still possible to derive a duality relation between the trace-class and bounded operator spaces, as we are going to briefly illustrate. Starting from the space $\mathscr{T}(\mathscr{H})$, we can define as before the dual set
\begin{equation}
\mathscr{T}^*(\mathscr{H})=\{ f: \mathscr{T}(\mathscr{H})\rightarrow \mathbb{C}| f \text{ linear and } \sup\limits_{||\sigma||_1\le 1}|f(\sigma)|<\infty\}.
\end{equation}
Now, for every $X\in \mathscr{B}(\mathscr{H})$, we can introduce a functional $f_X$ defined as $f_X(\sigma)=\tr(X\sigma)$, with
$|f_X(\sigma)|\le ||X||_{\infty}||\sigma||_1$ as a result of the Hölder inequality. Notice that, differently from the Hilbert-Schmidt scalar product, this relation is bilinear but it doesn't involve the adjoint operation on one element. In particular, it is possible to utilize the construction introduced with $f_X$ to show the isomorphism $\mathscr{T}^*(\mathscr{H})\cong \mathscr{B}(\mathscr{H})$.

Now that we introduced the operator spaces that are the main object of our analyses, we can focus on linear transformations onto such spaces, which are often called  \emph{superoperators} or \emph{supermaps}. Let $T: \dom(T)\subseteq S_p(\mathscr{H})\rightarrow S_p(\mathscr{H})$ be a superoperator, then similarly to the operator norm introduced in Eq.\eqref{op_norm_onH}, we can also define here the induced norm
\begin{equation}
||T||_{p,p}=\sup\limits_{a\neq 0}\frac{||T(a)||_p}{||a||_p}=\sup\limits_{||a||_p\le 1} ||T(a)||_p,
\end{equation}
which again provides the space $\mathscr{L}(S_p(\mathscr{H}))$ with a Banach space structure. 
In particular, $\text{p-p}$ norms are sub-multiplicative, i.e.
$||T_1 T_2||_{p,p}\le||T_1 ||_{p,p}||T_2||_{p,p} $. 
Mixed types of induced norms $||T||_{p,q}$ can be also introduced, although we will not make use of them in this work. 

Now, if we consider the Hilbert space $p=2$, we can commonly define an adjoint map $T^{\ddagger}$ via the Hilbert-Schmidt product (\cite{Dariusz2022}), namely 
\begin{equation}
\label{adj_relation}
(a,T(b))_{\text{HS}}=(T^{\ddagger}(a),b)_{\text{HS}},
\end{equation}
$\forall a,b \in S_2(\mathscr{H})$. In the other cases, one can make use of the Banach space duality discussed earlier. In particular, given  the map $T: \mathscr{T}(\mathscr{H})\rightarrow \mathscr{T}(\mathscr{H})$ acting onto the trace-class space, we can define the adjoint map  $T^{\ddagger}: \mathscr{B}(\mathscr{H})\rightarrow \mathscr{B}(\mathscr{H})$ via $\tr(XT(\sigma))=\tr(T^{\ddagger}(X)\sigma)$. Moreover, utilizing the Hölder inequality one easily show that $||T||_{1,1}=||T^{\ddagger}||_{\infty,\infty}$ for the induced norms.

Since in finite dimension the Schatten spaces are all isomorphic, these distinct notions become equivalent.
Physically speaking, the duality property provides the connection between the Schrödinger picture (namely, the evolution of states, which are trace-class objects) and the Heisenberg picture (namely, the evolution of bounded operators), as we will elaborate at the end of Section \ref{sec_maps}.

For completeness, we also include a brief comment on the different notions of convergence for operators, which will be useful in Section \ref{sec_maps}:
\begin{definition}
Let $S_p(\mathscr{H})$ be the Schatten spaces and let  $\{T_n\}_{n=1...,\infty} \subset \mathscr{L}(S_p(\mathscr{H}))$ be a sequence of (super)operators.  We say that the sequence converges to some  $T$
\begin{enumerate}
    \item uniformly, if  $\lim\limits_{n\rightarrow\infty}||T_n-T||_{p,p}=0$;
    \item strongly, if $\lim\limits_{n\rightarrow\infty}||T_n(a) -T(a)||_p=0$, $\forall a\in S_p(\mathscr{H})$;
    \item weakly, if $\lim\limits_{n\rightarrow\infty}|f(T_n(a) -T(a))|=0$, $\forall a\in S_p(\mathscr{H})$, $\forall f\in S_p^*(\mathscr{H}) $; 
\end{enumerate}
\end{definition}
For weak convergence in the case of $p=1$, because of the duality relation we can equivalently say that $\lim\limits_{n\rightarrow\infty}|\tr\big(X(T_n(\sigma)-T(\sigma) )\big)|=0$, $\forall \sigma\in \mathscr{T}(\mathscr{H})$,  $\forall X\in \mathscr{B}(\mathscr{H})$. 
The three types of convergence are shortly indicated as, respectively, $\text{u-}\lim\limits_{n\rightarrow\infty}T_n=T$, $\text{s-}\lim\limits_{n\rightarrow\infty}T_n=T$ and $\text{w-}\lim\limits_{n\rightarrow\infty}T_n=T$.
Once again, in finite dimension these notions are all equivalent, whereas  the hierarchy "uniform $\implies$ strong $\implies$ weak" always holds (\cite{ReedSimon1980}).

\subsection{\label{sec_channels}Quantum states and quantum channels}

In this section, we will briefly review the concept of quantum state and the related notion of quantum channel.

\begin{definition}
A quantum state (or density matrix/operator) is a self-adjoint and positive semi-definite operator $\rho\in\mathscr{L}(\mathscr{H})$ with $||\rho||_1=1$. The set of quantum states will be indicated with $\mathscr{S}_1^+$.
\end{definition}

The description in terms of density operators replaces the common notion of pure state $|\psi\rangle$ as a ray in a given Hilbert space, and it is ubiquitous when one deals with a subset of degrees of freedom of interest within a larger quantum system.

Once the notion of state is given, it is natural to ask what kind of transformations $T\in\mathscr{L}(\mathscr{B})$ preserve the subset $\mathscr{S}_1^+$, where $\mathscr{B}$ denotes a generic finite-dimensional Banach space here (i.e., we do not specify the norm). The following definitions and results can be suitably extended also to infinite-dimensional spaces, with the proper distinctions between bounded and trace-class operators.
\begin{definition}
Let $T:\mathscr{B}\rightarrow \mathscr{B}$ be a linear supermap, we say that
\begin{enumerate}
\item $T$ is Hermiticity-preserving (HP) if $(T(a))^{\dagger}=T(a^{\dagger})$, $\forall a\in \mathscr{B}$;
\item $T$ is unital if $T(1_H)=1_H$;
\item $T$ is trace-preserving (TP) if $\tr(T(a))=\tr(a)$, $\forall a\in \mathscr{B}$;
\item $T$ is positive (P) if $T(a)\ge 0$ for $\forall a\ge 0$.
\end{enumerate}
\end{definition}
Since it is possible to show that positivity implies HP (\cite{watrous2018}), we will generally call PTP any map $T$ such that $T(\mathscr{S}_1^+)\subseteq\mathscr{S}_1^+$. Moreover, given a TP map $T$, its dual map $T^{\ddagger}$ is always unital, and vice versa.

An important property is provided by the following theorem (\cite{RussoDye1966, David2006}):
\begin{theorem}[\textbf{Russo-Dye}]
Let $T:\mathscr{B}\rightarrow \mathscr{B}$ be a positive map, then $||T||_{\infty,\infty}=||T(1_H)||_{\infty}$.
\end{theorem}
As a consequence, we have the contractivity property of positive TP and positive unital maps:
\begin{proposition}
\label{lemma_contract}
Let $T:\mathscr{B}\rightarrow \mathscr{B}$ be a positive map, if additionally 
\begin{enumerate}
    \item $T$ is a unital map, then $||T||_{\infty,\infty}=1$;
    \item $T$ is a TP map, then $||T||_{1,1}=1$.
\end{enumerate}
\end{proposition}
\begin{proof}
If $T$ is unital, then using Russo-Dye theorem $||T||_{\infty,\infty}=||T(1_H)||_{\infty}=||1_H||_{\infty}=1$. If $T$ is TP, then its dual map $T^{\ddagger}$ is unital, hence using the duality between the $p=1$ and $p=\infty$ norms, $||T||_{1,1}=||T^{\ddagger}||_{\infty,\infty}=1$.
\end{proof}

An alternative proof of contractivity for PTP maps onto the subspace of self-adjoint operators can be found in Refs. \cite{Rivas2012, Kossakowski1972}.

In general, contractivity does not hold with respect to other norms, unless some additional restrictions are imposed (see for instance Ref.  \cite{David2006}). The spectral properties of PTP maps will be the object of  Section \ref{sec_maintheory}.

Now, suppose that our system is in contact with other degrees of freedom, which we generally call \emph{ancilla}, and that this composite system undergoes a process in the form $T\otimes 1_{B_A}\in \mathscr{L}(\mathscr{B}_S\otimes \mathscr{B}_A)$, where $\mathscr{B}_{S/A}$ are the operator space of system/ancilla, $T$ is a PTP map and $1_{B_A}$ is the identity superoperator. 

A perhaps surprising feature of quantum mechanics is the fact that PTP maps are actually not enough to guarantee the positivity of all composite states in $\mathscr{B}_S\otimes \mathscr{B}_A$, even if the ancilla is not directly subject to any evolution. In particular, it is well-known that initial \emph{entanglement} between system and ancilla can disrupt the positivity of the joint state (\cite{Rivas2012, nielsen2010}).
Since the presence of an "inert" ancilla cannot be always ruled out, a more restrictive class of transformations must be considered:

\begin{definition}
Let us consider $T\in\mathscr{L}(\mathscr{B})$, let $M_n(\mathbb{C})$ be the set of $n\times n$ complex matrices and let $1_{M_n}:  M_n(\mathbb{C})\rightarrow M_n(\mathbb{C})$ be the identity map. We say that $T$ is $n$-positive if $T\otimes 1_{M_n}: \mathscr{B}\otimes M_n(\mathbb{C})\rightarrow \mathscr{B}\otimes M_n(\mathbb{C}) $ is a positive map. If $T$ is $n$-positive for any $n\in\mathbb{N}$, then we say that $T$ is completely positive (CP).
\end{definition}

In the quantum information theory literature, CPTP maps are also called \emph{quantum channels}.  The stronger condition imposed by the CP property allows us to fully characterize quantum channels.
More specifically, a first fundamental result is (\cite{Choi1975})

\begin{theorem}[\textbf{Choi}]
Let $T\in \mathscr{L}(\mathscr{B})$ be a linear map and $N=\dim(\mathscr{H})$, then the following are equivalent
\begin{enumerate}
\item $T$ is $N$-positive;
\item $(T\otimes 1_{M_N})(|\Omega\rangle\langle\Omega|)\ge 0$, where $|\Omega\rangle\in \mathscr{H}\otimes \mathscr{H}$ is any maximally entangled state;
\item $T$ is CP.
\end{enumerate}

\end{theorem}

If $T$ is a CPTP map, upon normalization the  so-called Choi matrix $(T\otimes 1_{M_N})(|\Omega\rangle\langle\Omega|)$ is a quantum state acting on the enlarged Hilbert space $ \mathscr{H}\otimes \mathscr{H}$. This isomorphism between CPTP maps and quantum states, which is also credited to Jamiolkowski (\cite{Jamiolkowski1972}), is known as \emph{channel-state duality}.

A direct consequence of Choi's theorem, that was already pointed out in his seminal paper, is the representation theorem named after Kraus (\cite{Kraus1971}):

\begin{theorem}[\textbf{Kraus}]
\label{th_kraus}
Let $T\in\mathscr{L}(\mathscr{B})$ be a linear map, then $T$ is CP if and only if there exists a set of (Kraus) operators $\{K_{\alpha}\}_{\alpha=1,...,R}\subset \mathscr{B}$, such that
\begin{equation}
T(\cdot )=\sum\limits_{\alpha=1}^RK_{\alpha}\cdot  K_{\alpha}^{\dagger}.
\end{equation}
Moreover, $T$ is also TP if and only if $\sum\limits_{\alpha=1}^{R}  K_{\alpha}^{\dagger}K_{\alpha}=1_H$.
\end{theorem}

Given the Kraus set $\{K_{\alpha}\}_{\alpha=1,...,R}$, the adjoint CP map $T^{\ddagger}$ admits the corresponding decomposition $T^{\ddagger}(\cdot)=\sum\limits_{\alpha=1}^RK_{\alpha}^{\dagger}\cdot  K_{\alpha}$.

The Kraus decomposition of a given CP map is not unique and different Kraus sets can also differ in the number of operators; in particular, the minimal number of Kraus operators for $T$ is known as the Kraus rank, and it is possible to show that corresponds to the rank of the Choi matrix. As a matter of fact, given a CP map it is possible to find an uncountable set of Kraus decompositions, as a result of the celebrated \emph{Stinespring's dilation theorem} (\cite{Stinespring1955}). The most general formulation of the theorem is grounded in the theory of operator algebras, which we will just briefly mention in Section \ref{sec_maintheory}. For our purposes, we can state a finite-dimensional version of the result as follows

\begin{theorem}[\textbf{Stinespring}]
\label{th_stinespring}
Let $\mathscr{H}_S$ be a finite-dimensional Hilbert space, and $T\in \mathscr{L}(\mathscr{B}(\mathscr{H}_S))$ be a CP unital map. Then there exist
\begin{enumerate}
    \item an auxiliary Hilbert space $\mathscr{H}_A$ (dilation space),
    \item a bounded operator $V:\mathscr{H}_S\rightarrow \mathscr{H}_S\otimes \mathscr{H}_A$ with $V^{\dagger} V=1_S$ (isometry),
\end{enumerate}
such that 
\begin{equation}
\label{eq_stins_dilunital}
T(a)=V^{\dagger}(a \otimes 1_A)V, 
\end{equation}
$\forall a\in \mathscr{B}(\mathscr{H}_S)$.
\end{theorem}

This result requires a few comments. First, for the sake of completeness we mention that in the most general formulation of the theorem the map $T$ does not need to act on the space $\mathscr{B}(\mathscr{H}_S)$, but it is defined on a generic algebra of operators  $\mathscr{A}$ (to be precise, a C*-algebra). In that case, one has that $T(\cdot)=V^{\dagger}\pi(\cdot) V$, where the map $\pi: \mathscr{A}\rightarrow \mathscr{B}(\mathscr{H}_S\otimes \mathscr{H}_A)$  satisfies the properties $\pi(ab)=\pi(a)\pi(b)$, $(\pi(a))^{\dagger}=\pi(a^{\dagger})$, $\pi(1_{\mathscr{A}})=1_{S\otimes A}$, $\forall a,b \in \mathscr{A}$.  Now, the triple $(\pi, V,\mathscr{H}_A)$ is called a \emph{Stinespring representation} of $T$. In our case, since we fix $\pi(a)=a\otimes 1_A$, we simply refer to the tuple $(V,\mathscr{H}_A)$ as Stinespring representation. 
In general, we can always consider alternative representations of the same map $T$, as $(V^{'},\mathscr{H}_A^{'})$.

Second, although we stated the theorem for CP unital maps, we can clearly obtain an equivalent representation also for CPTP maps. More precisely, let $T: \mathscr{T}(\mathscr{H}_S)\rightarrow   \mathscr{T}(\mathscr{H}_S)$ be a CPTP map, then we can consider the (CP unital) dual map $T^{\ddagger}: \mathscr{B}(\mathscr{H}_S)\rightarrow   \mathscr{B}(\mathscr{H}_S)$ and, applying Theorem \ref{th_stinespring}, we obtain
\begin{equation}
\begin{aligned}
\tr_S\big(\sigma^{\dagger} T^{\ddagger}(a)\big)&=\tr_S\big(\sigma^{\dagger} V^{\dagger} (a\otimes 1_A)V\big) \\
&=\tr_{S\otimes A}\big((V\sigma^{\dagger} V^{\dagger})(a\otimes 1_A)\big)=\tr_S\big(\tr_A(V\sigma^{\dagger} V^{\dagger})a\big),
\end{aligned}
\end{equation}
$\forall a\in \mathscr{B}(\mathscr{H}_S)$,  $\forall \sigma\in \mathscr{T}(\mathscr{H}_S)$,
which implies that $T(\cdot)=\tr_A(V \cdot V^{\dagger})$. Now, let $|\Psi_A\rangle\in \mathscr{H}_A$, we can introduce a global unitary operator (as a consequence of the isometry property) $U: \mathscr{H}_S\otimes \mathscr{H}_A\rightarrow\mathscr{H}_S\otimes \mathscr{H}_A$ such that $V|\psi\rangle=U(|\psi\rangle \otimes |\Psi_A\rangle)$, $\forall |\psi\rangle\in \mathscr{H}_S$, which gives  
\begin{equation}
\label{eq_stines_cptpmaps}
T(\cdot)=\tr_A\big(U (\cdot \otimes |\Psi_A\rangle\langle \Psi_A|)U^{\dagger} \big).
\end{equation}
The latter equation has a deep physical interpretation. The auxiliary space plays the role of an environment (ancilla), whereas the global unitary $U$ can be regarded as a unitary process acting on the closed system comprising both $S$ and $A$. In other words, any quantum channel can be seen as the result of a partial tracing over some degrees of freedom in an enlarged space. 
Moreover,  utilizing any orthonormal basis on $\mathscr{H}_A$,  one can easily show that Eq.\eqref{eq_stines_cptpmaps} implies the  decomposition in Theorem \ref{th_kraus}, where the Kraus rank is upper bounded by the dimension of the auxiliary space $\mathscr{H}_A$.

Finally, we mention the important inequality (\cite{Kadison1952})

\begin{theorem}[\textbf{Kadison-Schwarz}]
Let $\mathscr{B}(\mathscr{H})$ be the Banach space of bounded operators on $\mathscr{H}$, and  $T\in \mathscr{L}(\mathscr{B}(\mathscr{H}))$ be a 2-positive map, then
\begin{equation}
\label{eq_KS}
T(a^{\dagger})T(a)\le ||T(1_H)||_{\infty} T(a^{\dagger} a),
\end{equation}
$\forall a\in \mathscr{B}(\mathscr{H})$.
\end{theorem}

\begin{proof}
If $T(1_H)=0$, then by Russo-Dye theorem is $T=0$, hence the inequality is trivially satisfied. Let us assume $||T(1_H)||_{\infty}\neq 0$.
Since the map $T$ is 2-positive, by definition
\begin{equation}
(T\otimes 1_2)(A^{\dagger}A)\ge 0,
\end{equation}
for any $A\in \mathscr{B}(\mathscr{H})\otimes \mathscr{B}(\mathbb{C}^2)$, thus if we consider 

\begin{equation}
A=\left[
\begin{array}{cc}
a & 1_H \\
0 & 0 \\
\end{array}
\right],
\end{equation}
we obtain
\begin{equation}
(T\otimes 1_2)(A^{\dagger}A)=\left[
\begin{array}{cc}
T(a^{\dagger} a) & T(a^{\dagger})  \\
T(a) &  T(1_H)\\
\end{array}
\right]\le \left[
\begin{array}{cc}
T(a^{\dagger} a) & T(a^{\dagger})  \\
T(a) & || T(1_H)||_{\infty}1_H\\
\end{array}
\right],
\end{equation}
where we made use of the general property $X\le ||X||_{\infty}1_H$ for every $X\ge 0$.
But, utilizing the general decomposition 
\begin{equation}
\begin{aligned}
\left[
\begin{array}{cc}
Y & X^{\dagger} \\
X & Z \\
\end{array}
\right]=&
\left[
\begin{array}{cc}
1 & X^{\dagger} Z^{-1}  \\
0 & 1 \\
\end{array}
\right]
\left[
\begin{array}{cc}
Y-X^{\dagger} Z^{-1} X & 0 \\
0 & Z\\
\end{array}
\right]
\left[
\begin{array}{cc}
1 & 0 \\
Z^{-1} X & 1 \\
\end{array}
\right],
\end{aligned}
\end{equation}
we clearly see that positivity implies 
\begin{equation}
Y-X^{\dagger} Z^{-1}X= T(a^{\dagger} a)-T(a^{\dagger} )|| T(1_H)||_{\infty}^{-1}T(a )\ge 0.
\end{equation}

\end{proof}

Additional operator inequalities can be found in Ref.\cite{Wolf2012}.

\subsection{\label{sec_maps}Quantum Dynamical Semigroups}

So far, we just discussed the class of allowed transformations of quantum states and their representations. In this section, a description in terms of a continuous-time evolution will be given.

\begin{definition}
\label{def_dynamicalmap}
Let $\mathscr{B}$ be a Banach space, a (quantum) dynamical map is a family $\{\Lambda_{t,0}\}_{t\ge 0}$ of linear maps on $\mathscr{B}$ such that 
\begin{enumerate}
    \item $\Lambda_{t,0}$ is CPTP, $\forall t\ge 0$;
     \item $\lim\limits_{t\rightarrow 0^+}\Lambda_{t,0}=1_B$.
\end{enumerate}
\end{definition}
For simplicity, the limit for $t\rightarrow 0$ is understood in terms of uniform convergence here.
A similar definition can be found in Ref.  \cite{Rivas2012}. In the following, we will discuss some specific families of dynamical maps.

The most relevant and largely studied class is represented by the so-called \emph{Quantum Dynamical Semigroups} (\cite{Gorini1976, Lindblad1976}). We will provide here two general definitions and then specialize in the cases of interest for us.

\begin{definition}[\textbf{Kossakowski}]
\label{def_koss}
Let $\mathscr{T}(\mathscr{H})=(\mathscr{L}(\mathscr{H}),||\cdot||_1)$ be the Banach space of trace-class operators on $\mathscr{H}$, then the one-parameter family $\{\Lambda_t:\mathscr{T}(\mathscr{H})\rightarrow \mathscr{T}(\mathscr{H})\}_{t\ge 0} $ of linear maps is a quantum dynamical semigroup if
\begin{enumerate}
\item  $\Lambda_t$ is a CP map $\forall t\ge 0$;
\item $\Lambda_t$ is a TP map $\forall t\ge 0$;
\item $\Lambda_t\Lambda_s=\Lambda_{t+s}$, $\forall t,s\ge 0$;
\item $\text{s-}\lim\limits_{t\rightarrow 0^+}\Lambda_t=1_B$ (strongly continuous).
\end{enumerate}
\end{definition}

\begin{definition}[\textbf{Lindblad}]
\label{def_lind}
Let $\mathscr{B}(\mathscr{H})=(\mathscr{L}(\mathscr{H}),||\cdot||_{\infty})$ be the Banach space of bounded operators on $\mathscr{H}$, then the one-parameter  family $\{\Phi_t:\mathscr{B}(\mathscr{H})\rightarrow \mathscr{B}(\mathscr{H})\}_{t\ge 0} $ of linear maps is a quantum dynamical semigroup if
\begin{enumerate}
\item  $\Phi_t$ is a CP map $\forall t\ge 0$;
\item $\Phi_t$ is a unital map, namely $\Phi(1_H)=1_H$, $\forall t\ge 0$;
\item $\Phi_t\Phi_s=\Phi_{t+s}$, $\forall t,s\ge 0$;
\item $\text{u-}\lim\limits_{t\rightarrow 0^+}\Phi_t=1_B$ (uniformly continuous).
\end{enumerate}
\end{definition}

As a historical note, in the original definition of Kossakowski only the positivity of the map was required, whereas Lindblad was the first to strengthen this assumption.

In finite-dimensional spaces, the notions of continuity are equivalent, with the spaces $\mathscr{B}(\mathscr{H}),\mathscr{T}(\mathscr{H})$ being isomorphic, and we can simply denote the space of operators with $\mathscr{B}$, without loss of generality. In particular, given a quantum dynamical semigroup $\{\Lambda_{t}\}_{t\ge 0}$ in the sense of Definition \ref{def_koss}, the  family of dual maps $\{\Lambda^{\ddagger}\}_{t\ge 0}$ satisfies the properties in Definition \ref{def_lind}, thus we will simply talk about CPTP semigroups or CP unital semigroups when working, respectively, in the Schrödinger or Heisenberg  picture.

In the infinite-dimensional case, the definition provided by Lindblad is slightly stronger and it implies some technical differences on how the \emph{generator} of the semigroup is defined (see also Ref.\cite{Bahns2019}). Focusing for the moment only on the semigroup structure, if uniform continuity is assumed as in Definition \ref{def_lind}, it is possible to show that the generator $\mathcal{L}: \mathscr{B}(\mathscr{H})\rightarrow \mathscr{B}(\mathscr{H})$ given by
\begin{equation}
\mathcal{L}\coloneqq \text{u-}\lim\limits_{t\rightarrow 0^+}\frac{\Lambda_t-1_B}{t}
\end{equation}
is always everywhere-defined, i.e. $\dom(\mathcal{L})=\mathscr{B}(\mathscr{H})$, and it is bounded.
On the other hand, if the weaker condition of strong continuity is placed, as for the semigroup in Definition\ref{def_koss} on $\mathscr{T}(\mathscr{H})$, then the generator is defined as $\mathcal{L}: D\subseteq\mathscr{T}(\mathscr{H})\rightarrow \mathscr{T}(\mathscr{H})$, where  the domain $D$  is
\begin{equation}
D=\Big\{\rho \in  \mathscr{T}(\mathscr{H})|\text{ } \exists\lim\limits_{t\rightarrow 0^+}\frac{\Lambda_t(\rho)-\rho}{t} \Big\},
\end{equation}
and 
\begin{equation}
\mathcal{L}\coloneqq \text{s-}\lim\limits_{t\rightarrow 0^+}\frac{\Lambda_t-1_B}{t}.
\end{equation}
In general, such a generator is unbounded, in the sense that, although  $\mathcal{L}(\rho)$ is well-defined by construction, namely $||\mathcal{L}(\rho)||_1<\infty$ for all $\rho\in D$, it can still be $||\mathcal{L}||_{1,1}=\infty$, or equivalently that there exists no positive constant $C$ such that $||\mathcal{L}(\rho)||_1\le C||\rho||_1$, $\forall\rho\in D$. 

As a simple example, let us consider the Hilbert space $\mathscr{H}=\Span\{|n\rangle\}_{n=0,...,\infty}$, which is isomorphic to the complex space of square-summable sequences $ l^2(\mathbb{C})$, and the Hamiltonian operator $H=\sum\limits_{n=0}^{\infty}\omega n|n\rangle\langle n|$ for $\omega>0$, as in the case of a quantum harmonic oscillator. We consider the Hamiltonian generator $\mathcal{L}(\cdot)=-\imath[H,\cdot]$ and the sequence $\{\sigma_n\}_{n=1,...,\infty}$ with $\sigma_n=\frac{1}{n}|n\rangle\langle 0|$, which is trace-class and convergent. It is not difficult to check that 
$||\mathcal{L}(\sigma_n)||_1=\omega $, so $\sigma_n\in D$ for all $n$, but $\frac{||\mathcal{L}(\sigma_n)||_1}{||\sigma_n||_1}\rightarrow \infty$, which clearly shows that the operator is unbounded.

For strongly continuous semigroups, as in the case of a (C)PTP semigroup, the characterization of the generator is provided by the \emph{Hille-Yosida theorem} (\cite{ReedSimon1980, Rivas2012})

\begin{theorem}[\textbf{Hille-Yosida}]
\label{th_hilleyosida}
Let $\mathscr{B}$ be a Banach space, $\mathcal{L}: D\subseteq\mathscr{B}\rightarrow \mathscr{B}$ be a linear operator, where $D=\dom(\mathcal{L})$, and $\text{Res}(\mathcal{L})=\{\lambda\in \mathbb{C}| \exists(\lambda1_B-\mathcal{L})^{-1}\}$ be the resolvent set. Then $\mathcal{L}$ is the generator of a strongly continuous contractive semigroup if and only if
\begin{enumerate}
    \item $\mathcal{L}$ is closed and $D$ is dense in $\mathscr{B}$;
    \item For any $\lambda\in \mathbb{C}$ such that $\Re(\lambda)>0$, then $\lambda\in \text{Res}(\mathcal{L})$ and $||(\lambda1_B-\mathcal{L})^{-1}||\le \frac{1}{\Re(\lambda)}$ .
\end{enumerate}
\end{theorem}
We just briefly comment on the two conditions. When introducing the two definitions of semigroups due to Lindblad and Kossakowski, we pointed out the difference between the domain $D$ of the generator in the uniformly continuous case (where $D=\mathscr{B}$) and the strongly continuous (where $D\subset \mathscr{B}$). The first condition in Theorem \ref{th_hilleyosida}, however, implies that the domain of the generator is dense in the Banach space, which means that every operator in $\mathscr{B}$ can be approximated via a sequence of elements in the domain. The density property represents a remarkably "optimal" situation, since for $\mathscr{B}=\mathscr{T}(\mathscr{H})$ every trace-class operator (states included) can be arbitrarily approximated by operators $\sigma_n$ for which $\mathcal{L}(\sigma_n)$ is well-defined. 
On the other hand, the second condition implies that the spectrum of the generator is made of complex numbers with non-positive real part. The spectral properties will be extensively discussed in the coming sections.
For completeness, we underline that the theorem can be actually extended to larger classes of strongly continuous semigroups which are not contractive (see for instance Ref.\cite{Bahns2019}).

Additionally, for quantum dynamical semigroups the structure of the generator can be completely characterized, a result which represents probably the most important finding in the theory of open quantum systems. This is the celebrated GKLS generator, since it was independently and simultaneously derived by \emph{Gorini, Kossakowski} and \emph{Sudarshan} in the finite-dimensional case for CPTP semigroups (\cite{Gorini1976}) and \emph{Lindblad} in the infinite-dimensional case and for uniformly continuous CP unital semigroups (\cite{Lindblad1976}). For simplicity, we state the theorem following the results in Ref.  \cite{Gorini1976}:

\begin{theorem}[\textbf{Gorini-Kossakowski-Lindblad-Sudarshan}]
\label{th_GKLS}
Let $\{\Lambda_{t}\}_{t\ge 0}$ be a family of linear maps onto $\mathscr{L}(\mathscr{H})$, with $\mathscr{H}$ finite-dimensional Hilbert space. Then $\{\Lambda_{t}\}_{t\ge 0}$ is a quantum dynamical semigroup in the sense of Definition \ref{def_koss} if and only if the generator can be written in the form
\begin{equation}
\label{eq_gklscan}
\mathcal{L}(\cdot)=-\imath[H,\cdot]+\sum\limits_{\alpha}\gamma_{\alpha}\Big( L_{\alpha}\cdot L_{\alpha}^{\dagger}-\frac{1}{2}\{L_{\alpha}^{\dagger}L_{\alpha}, \cdot\} \Big),
\end{equation}
where $H=H^{\dagger} \in \mathscr{L}(\mathscr{H})$, $\{L_{\alpha}\}_{\alpha}\subset\mathscr{L}(\mathscr{H})$ and $\gamma_{\alpha}\ge 0$, $\forall \alpha$.

\end{theorem}
If a quantum system's dynamics is governed by a CPTP semigroup, then its state $\rho$ at time $t=0$ is mapped to $\rho(t)\coloneqq\Lambda_{t}(\rho)=e^{t\mathcal{L}}(\rho)$ for all $t\ge 0$. 

The exponential form of the map $\Lambda_t=e^{t\mathcal{L}}$ explicitly highlights a group composition law $\Lambda_t\Lambda_s=\Lambda_{t+s}$; in principle, although the inverse map $\Lambda_t^{-1}=e^{-t\mathcal{L}}=\Lambda_{-t}$ is mathematically well-defined, a general result establishes that the inverse of a CPTP map is generally not CPTP, unless only unitary evolutions given by pure Hamiltonian generators are considered (\cite{Rivas2012}). This finding motivates the requirement of a \emph{semigroup} structure, namely for $t\ge 0$ instead of $t\in \mathbb{R}$, for the description of dissipative quantum systems.

By differentiation of $\rho(t)\coloneqq\Lambda_{t}(\rho)=e^{t\mathcal{L}}(\rho)$, we obtain that the evolution is given by the \emph{homogeneous} differential equation
\begin{equation}
\label{eq_homog_gkls}
\frac{d}{dt}\rho(t)=\mathcal{L}(\rho(t)),
\end{equation}
which is called \emph{GKLS master equation}. Although Eq.\eqref{eq_homog_gkls} is a direct consequence of the theory of CPTP semigroups, the equation itself has appeared in several papers way before the seminal works summarized in Theorem \ref{th_GKLS}.
We refer to Ref.  \cite{Dariusz2017} for a comprehensive history.

In the unbounded case, the statement of Theorem \ref{th_GKLS} is not necessary and sufficient anymore, in the sense that it is possible to obtain legitimate generators which are not in the form of Eq.\eqref{eq_gklscan} (see for instance Ref.  \cite{Siemon2017}).

Finally, we comment on the structure of the generator for quantum dynamical semigroups in the sense of Definition \ref{def_lind}, namely for CP unital maps. This can be directly obtained utilizing the adjoint definition in Eq.\eqref{adj_relation}, which leads to
\begin{equation}
\mathcal{L}^{\ddagger}(\cdot)=\imath[H,\cdot]+\sum\limits_{\alpha}\gamma_{\alpha}\Big( L_{\alpha}^{\dagger}\cdot L_{\alpha}-\frac{1}{2}\{L_{\alpha}^{\dagger}L_{\alpha}, \cdot\} \Big),
\end{equation}
generating the semigroup $\{\Lambda^{\ddagger}_t=e^{t\mathcal{L}^{\ddagger}} \}_{t\ge 0}$. 
Given an operator $O$, then the adjoint map describes the evolution of the Heisenberg picture operator $O_H(t)=\Lambda^{\ddagger}_t(O)$, which obeys the differential equation $\frac{d}{dt}O_H(t)=\mathcal{L}^{\ddagger}(O_H(t))$ (see also Ref.\cite{Breuer2007}).

\section{\label{sec_maintheory}Main theory}

The following section is devoted to providing  a self-contained introduction to the theory of relaxation. Our focus will be on finite-dimensional systems, although some of the results that we are going to discuss, which were originally formulated within the framework of operator algebras, are valid also in the infinite-dimensional case. In light of these considerations, while we preserve the original derivations when possible, we will also provide alternative proofs for some results.

\subsection{Spectrum of positive maps}

We will start with a general description of the spectrum of positive maps. Later on, we will specialize to the case of quantum channels, and finally quantum dynamical semigroups. Following the notation introduced in the previous section, here $\mathscr{B}$ is a finite-dimensional Banach space representing the space of operators onto the system Hilbert space $\mathscr{H}$, unless differently specified. 

The first result we need is the renowned

\begin{theorem}[\textbf{Brouwer's fixed point}]
Let $K\subseteq \mathbb{R}^d$ be a non-empty, compact and convex subset and let $f: K\rightarrow K$ be a continuous function, then there exists $x\in K$ such that $f(x)=x$.
\end{theorem}

Since $\mathscr{B}$ is isomorphic to the Euclidean space, we can easily employ this result to prove the general existence of fixed points for positive maps:
\begin{theorem}
\label{th_fixpoint_exists}
Let  $\Lambda: \mathscr{B}\rightarrow \mathscr{B}$ be a PTP map, then there exists $\rho\in \mathcal{S}_1^+$ such that $\Lambda(\rho)=\rho$.
\end{theorem}
\begin{proof}
Let us consider the restriction of the map to $\mathcal{S}_1^+$, such that $\Lambda(\mathcal{S}_1^+)\subseteq \mathcal{S}_1^+$, then since $\Lambda$ is a contraction in the $p=1$ norm is also continuous. The existence of the fixed point follows from Brouwer's theorem, given that $\mathcal{S}_1^+$  is non-empty,
\begin{enumerate}
    \item convex, since $\lambda\rho_1+(1-\lambda)\rho_2\in \mathcal{S}_1^+$, $\forall\lambda\in[0,1], \forall\rho_1,\rho_2 \in\mathcal{S}_1^+$;
    \item compact, since it is a closed and bounded set (\emph{Heine-Borel theorem}). Boundedness follows from the fact that $||\rho||<\infty$ (with respect to any norm, in finite dimension), whereas closedness is a consequence of the continuity of the trace operation and of the positive semi-definiteness.
\end{enumerate}
\end{proof}

The spectrum of positive maps is  characterized by the following result (\cite{Wolf2012})
\begin{lemma}
\label{lemma_spptp}
Let $\Lambda:\mathscr{B}\rightarrow\mathscr{B}$ be a PTP (or P unital) map and let $\lambda\in \Sp(\Lambda)$ be a generic eigenvalue, then
\begin{enumerate}
    \item $|\lambda|\le 1$ and in particular $\exists \lambda=1$;
    \item if $\lambda\in \Sp(\Lambda)$, then $\lambda^*\in\Sp(\Lambda)$; moreover, if $\sigma\in \mathscr{B}$ such that $\Lambda(\sigma)=\lambda\sigma$, for $\lambda\neq 1$, and $\Lambda$ is TP, then $\tr(\sigma)=0$.
\end{enumerate}
\end{lemma}
\begin{proof}

We are going to prove the statements for $\Lambda$ PTP map, with similar arguments holding for the unital case. For the first property, we can simply invoke Lemma \ref{lemma_contract}, which implies that $||\Lambda(\sigma)||_1\le ||\Lambda||_{1,1}||\sigma||_1\le ||\sigma||_1$, $\forall\sigma\in\mathscr{B}$, hence if $\sigma$ is an eigenoperator with respect to the eigenvalue $\lambda$, it follows that $||\Lambda(\sigma)||_1=|\lambda|||\sigma||_1\le ||\sigma||_1$, i.e. $|\lambda|\le 1$. In particular,  Theorem \ref{th_fixpoint_exists} ensures that there exists at least one state $\rho$ such that $\Lambda(\rho)=\rho$.

The second property simply follows from the fact that $\Lambda$ is also HP and from the TP condition. 

\end{proof}

If the hypothesis of TP (unital) map is dropped, the latter results can be still generalized and in particular the dominant eigenvalue $\lambda=1$ is replaced by the spectral radius. Furthermore, we observe that in principle positive maps can have negative eigenvalues (see Section \ref{ex_spPmaps} for an example).

The eigenvalues lying at the boundary $|\lambda|=1$ constitute the so-called \emph{peripheral spectrum}, which plays a central role in our analysis.
In particular, we will distinguish two important subsets 

\begin{definition}
Let $\Lambda:\mathscr{B}\rightarrow\mathscr{B}$ be a PTP map, $F_{\Lambda}=\{a\in\mathscr{B}|\text{\space} \Lambda(a)=a\}$ denotes the subset of fixed points. 
\end{definition}

\begin{definition}
Let $\Lambda:\mathscr{B}\rightarrow\mathscr{B}$ be a PTP map, 
$\chi_{\Lambda}=\{a\in\mathscr{B}|\Lambda(a)=\lambda a \text{ s.t }\lambda\neq 1, |\lambda|=1, a \neq 0 \}$
denotes the subset of (nonzero) nonstationary peripheral modes.
\end{definition}

The latter subset excludes by definition the fixed points. Fixed points and nonstationary peripheral modes generally constitute the so-called \emph{limit set}.
Identical nomenclature will be used if the map is unital instead of TP.
Moreover, we observe that, while $F_{\Lambda}$ is closed under linear combinations, the set $\chi_{\Lambda}$ does not constitute a vector space in general.

Now we move to consider the case of a continuous evolution as given by a  (C)PTP semigroup $\{\Lambda_{t}\}_{t\ge 0}$. In this case, we can define a generator $\mathcal{L}=\lim\limits_{t\rightarrow 0^+}\frac{\Lambda_t-1_B}{t}$, with similar spectral properties of the map, in particular
\begin{lemma}
Let $\mathcal{L}:\mathscr{B}\rightarrow\mathscr{B}$ be the generator of a PTP semigroup and let $\lambda\in \Sp(\mathcal{L})$ be a generic eigenvalue, then
\begin{enumerate}
    \item $\Re(\lambda)\le 0$ and in particular $\exists \lambda=0$;
    \item if $\lambda\in \Sp(\mathcal{L})$, then $\lambda^*\in\Sp(\mathcal{L})$; moreover, if $\sigma\in \mathscr{B}$ such that $\mathcal{L}(\sigma)=\lambda\sigma$, for $\lambda\neq 0$, then $\tr(\sigma)=0$.
\end{enumerate}
\end{lemma}
\begin{proof} 
The first property follows directly from  \emph{Hille-Yosida theorem}, since the semigroup is contractive, and the presence of a non-trivial kernel, which can be easily shown combining the property $\mathcal{L}^{\ddagger}(1_H)=0$ and the rank-nullity theorem in finite dimension. The rest is obtained by the same arguments in Lemma \ref{lemma_spptp}.
\end{proof}

We notice that for a continuous semigroup evolution, since the spectrum of the map $\Lambda_t$ changes at every time, the definition of the nonstationary peripheral modes requires a careful clarification. In particular, if $\Lambda_t(X)=e^{\imath \omega t}X$ for $\omega \in \mathbb{R}$, there are infinite times such that $e^{\imath\omega t}=1$, hence the identification of $X$ as a peripheral mode appears to be ambiguous. Therefore, for semigroups evolutions  we will always refer to fixed points and nonstationary peripheral modes in terms of the spectrum of the generator $\mathcal{L}$; namely, those operators such that, respectively, $\mathcal{L}(X)=0$ and $\mathcal{L}(X)=\imath \omega X$ for $\omega \neq 0, \omega\in \mathbb{R}$.  This distinction will be implicitly assumed throughout the rest of the tutorial, especially in Section \ref{sec_relgkls}.

In general, the spectral decomposition of a non-Hamiltonian generator $\mathcal{L}$ presents three different scenarios:

\begin{enumerate}
\item $\mathcal{L}$ is a \emph{normal} map, i.e. $[\mathcal{L},\mathcal{L}^{\ddagger}]=0$. In this case, the spectral theorem  for normal operators holds and it is possible to find an orthonormal basis of eigenoperators (with respect to the Hilbert-Schmidt product). In particular, both $\mathcal{L}$ and $\mathcal{L}^{\ddagger}$ are diagonalized via the same unitary transformation, i.e. their sets of eigenoperators are equal.
\item $\mathcal{L}$ is not normal, but still diagonalizable. That is, it is possible to find enough linearly independent eigenoperators, which form a non-orthonormal basis. For each eigenvalue $\lambda$, the algebraic multiplicity $m_{a}(\lambda)$ and the geometric multiplicity $m_g(\lambda)$ coincide. The transformation that diagonalizes the generator is not unitary, and one must distinguish the eigenoperators of the adjoint map. In particular, given $\lambda \in \Sp(\mathcal{L})$ with degeneracy $m_a(\lambda)$, the operators $\{ r_{\alpha}^{(\lambda)}\}_{\alpha=1,...,m_a(\lambda)}$ such that $\mathcal{L}(r_{\alpha}^{(\lambda)})=\lambda r_{\alpha}^{(\lambda)}$ are called \emph{right} eigenoperators of $\mathcal{L}$, whereas $\{ l_{\alpha}^{(\lambda)}\}_{\alpha=1,...,m_a(\lambda)}$ such that
$\mathcal{L}^{\ddagger}(l_{\alpha}^{(\lambda)})=\lambda^* l_{\alpha}^{(\lambda)}$  are called \emph{left}  eigenoperators of $\mathcal{L}$. Right and left eigenoperators are clearly not orthogonal, but they can always be normalized such that a \emph{biorthogonality} relation is satisfied, namely $(l_{\alpha}^{(\lambda)}, r_{\beta}^{(\lambda^{'})})_{\text{HS}}=\delta_{\lambda,\lambda^{'}}\delta_{\alpha,\beta}$ (\cite{Ashida2020}).
\item $\mathcal{L}$ cannot be diagonalized (defective).
In such situations, one can rely on the \emph{Jordan decomposition} (\cite{Lang1987, Ashida2020}). Briefly, given any matrix representation $[\mathcal{L}]$ of the generator, the Jordan theorem  states that there exists an invertible matrix $S$ such that
\begin{equation}
[\mathcal{L}]=S\bigoplus_{j} \Big( \lambda_j 1_j+N_j\Big)S^{-1},
\end{equation}
where $1_j$ is a $d_j\times d_j$ identity matrix, while $N_j$ is a $d_j\times d_j$ matrix  with zeros everywhere but on the upper diagonal, as
\begin{equation}
N_j=\begin{pmatrix}
0 & 1 &  & &  \\
  & 0 & 1 &  & \\
    & & \ddots &  & \\
    &     &  & 0  & 1  \\
\end{pmatrix},
\end{equation}
which satisfies the property $(N_j)^{d_j}=0$. The Jordan canonical form is associated to the existence of so-called \emph{generalized eigenoperators} (Jordan basis), that is, for $\lambda\in \Sp(\mathcal{L})$, it is possible to find a set of linearly independent operators $\{\eta_{\alpha}^{(\lambda)}\}_{\alpha=1,...,d}$ such that 
\begin{equation}
\begin{aligned}
\mathcal{L}(\eta_{1}^{(\lambda)})&=\lambda \eta_{1}^{(\lambda)}, \\
\mathcal{L}(\eta_{\alpha}^{(\lambda )})&=\lambda \eta_{\alpha}^{(\lambda )}+\eta_{\alpha-1}^{(\lambda )}, \text{ for }\alpha\ge 2.
\end{aligned}
\end{equation}
If a given eigenvalue $\lambda$ is associated to different Jordan blocks with sizes $d_j(\lambda)$, then $m_g(\lambda)$ is exactly the number of Jordan blocks relative to $\lambda$, whereas $m_a(\lambda)=\sum\limits_j d_j(\lambda)$.
An example concerning the Jordan decomposition of a GKLS generator can be found in Section \ref{jordan_form_gkls}.

\end{enumerate}

The Jordan decomposition of the generator implies that the map $\Lambda_t$ can be also written in the block-diagonal form
\begin{equation}
\label{eq_blockdiag_map}
[\Lambda_t]=S\bigoplus_{j} \Big( e^{t\lambda_j}e^{t N_j}\Big)S^{-1}.
\end{equation}
We underline that in principle one could make use of the Jordan basis of $\Lambda_t$ directly, however this would require a time-dependent matrix $S_t$, which is the reason why it is more convenient to address the decomposition of the generator.

Finally, we conclude this section with two important observations concerning the long-time dynamics and the block-diagonal decomposition in Eq.\eqref{eq_blockdiag_map}:
\begin{enumerate}
\item Given that $N_j$ is nilpotent,  $e^{t N_j}$ is a matrix polynomial in $t$ and thus the exponential factor $e^{t\lambda_j}$ represents the dominant contribution for large times. Since $\Re(\lambda_j)\le 0$, it is clear that for $t\rightarrow \infty$ the  dynamics is attractive towards the subspaces (blocks) corresponding to the peripheral spectrum of $\Lambda_t$, as for those eigenvalues $\Re(\lambda_j)=0$.
\item If $\Re(\lambda)=0$, so $\lambda=\imath \omega$ for some $\omega\in\mathbb{R}$, then its geometric and algebraic multiplicities are equal, i.e. the Jordan block is trivial (\cite{Schirmer2010, Albert2014}). To see why, we can consider a simple example of generator with a two-dimensional Jordan block, so there exist operators $\eta_1,\eta_2$ such that 
\begin{equation}
\begin{aligned}
\mathcal{L}(\eta_1)=&\lambda\eta_1, \\
\mathcal{L}(\eta_2)=&\lambda\eta_2+\eta_1. \\
\end{aligned}
\end{equation}
Hence, the evolution map restricted to $W=\Span\{\eta_1,\eta_2\}$ reads
\begin{equation}
[\Lambda_t|_W]=e^{\lambda t}\begin{pmatrix}
1 & t\\
0 & 1 \\
\end{pmatrix},
\end{equation}
which implies that
\begin{equation}
||\Lambda_t||_{1,1}\ge \frac{||\Lambda_t(\eta_2)||_1}{||\eta_2||_1}=\frac{|e^{\imath\omega t}| ||t\eta_1+\eta_2||_1}{||\eta_2||_1}\ge \frac{t||\eta_1||_1}{||\eta_2||_1}-1.
\end{equation}
Since $\Lambda_t$ is \emph{uniformly bounded} in $t$, as in particular $||\Lambda_t||_{1,1}=1$, the inequality
$2\ge \frac{t||\eta_1||_1}{||\eta_2||_1}$ is clearly violated for large times, and more generally any matrix norm would blow up asymptotically.
\end{enumerate}

\subsection{Limit set of positive maps}

\begin{figure}[!ht]
\centering
\includegraphics[width=0.9\linewidth]{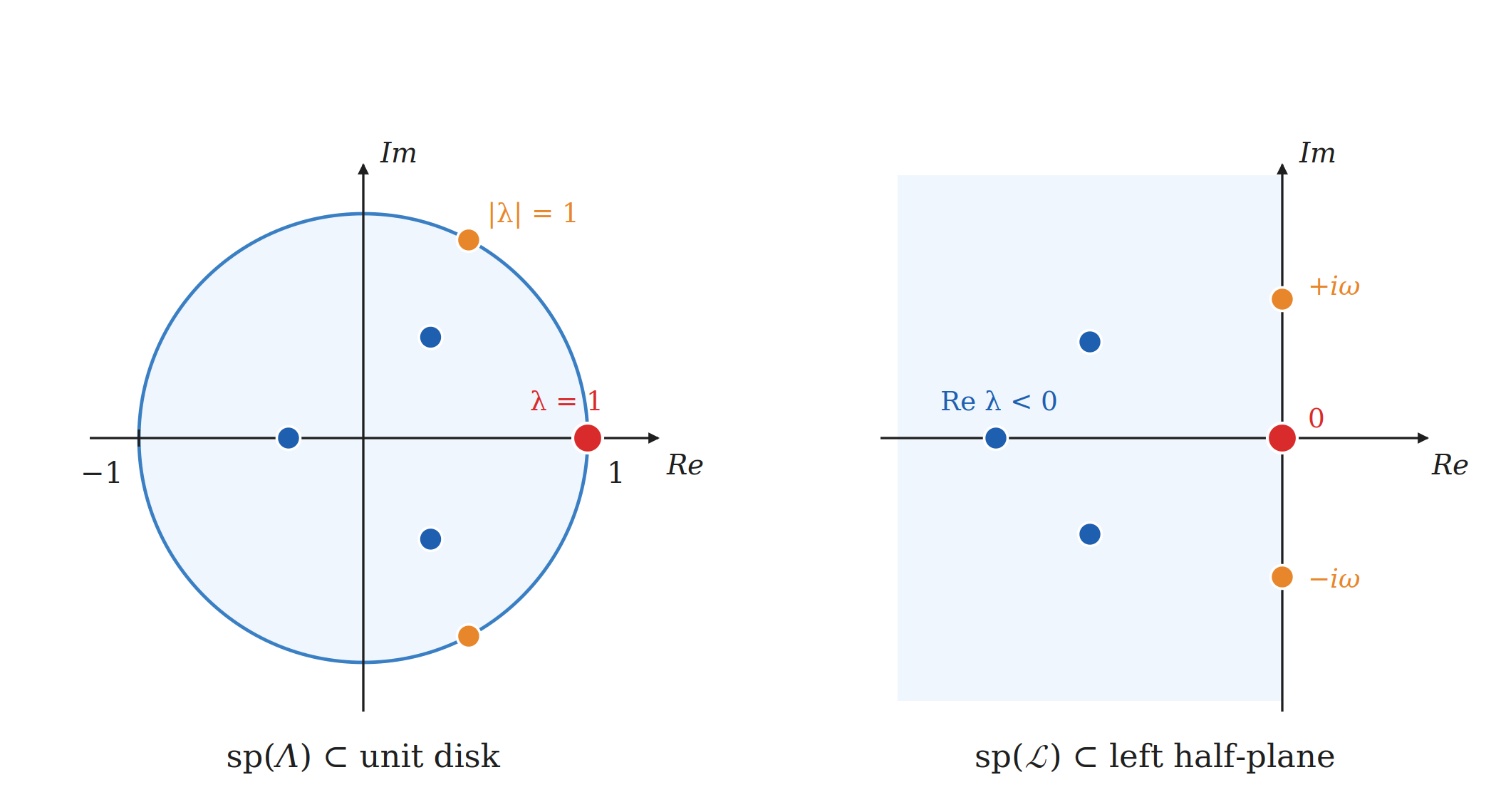}
\caption{Spectral landscape of a PTP map $\Lambda$ (left), with the eigenvalues contained inside the complex unit circle, and of
the generator $\mathcal{L}$ of a PTP semigroup (right), with eigenvalues belonging to the negative real half-plane.
The red points indicate the corresponding elements in the limit set, i.e. steady states and nonstationary peripheral modes. }
\label{fig_spectrum}
\end{figure}

We will now focus our attention on the properties of the \emph{limit set}. Starting from the set of fixed points (\cite{Burgarth2013}), we have
\begin{proposition}
\label{prop_burg}
Let $\Lambda:\mathscr{B}\rightarrow\mathscr{B}$ be a PTP map, then
\begin{enumerate}
    \item If $a\in F_{\Lambda}$, then $a^{\dagger}\in F_{\Lambda}$;
    \item Let $a=a^{\dagger}\in F_{\Lambda}$ and $a=a_+-a_-$ with $a_{\pm}\ge 0$, $a_+ a_-=0$, then $\Lambda(a_{\pm})=a_{\pm}$.
\end{enumerate}
\end{proposition}
\begin{proof}
Since $\Lambda$ is HP, we have that $a^{\dagger}=(\Lambda(a))^{\dagger}=\Lambda(a^{\dagger})$, hence $a^{\dagger}$ is also a fixed point. Now let us consider $a=a^{\dagger}$, utilizing its spectral decomposition $a=\sum\limits_n a_n P_n$, with $P_n$ a complete set of projectors onto the underlying Hilbert space $\mathscr{H}$ and $a_n\in \mathbb{R}$, we can split $a=a_+-a_-$ as in the hypothesis. Let $P_{\pm}$ be the nonnegative and negative spectral projectors, namely $P_+=\sum\limits_{n|a_n\ge 0}P_n$, and similarly for $P_-$. Utilizing the fact that $a_{+}=P_+a$ and $\Lambda(a)=a$, we obtain
\begin{equation}
\begin{aligned}
\tr(a_+&)=\tr(P_+a)=\underbrace{\tr(P_+ \Lambda(a_+))}_{\ge 0}-\underbrace{\tr(P_+ \Lambda(a_-))}_{\ge 0}\\
&\le \tr(P_+\Lambda(a_+))\le \underbrace{||P_+||_{\infty}}_{=1} ||\Lambda(a_+)||_1=\tr(a_+),
\end{aligned}
\end{equation}
where the Hölder inequality and the contractivity of $\Lambda$ are used. But then, given that the equality is attained, we have 
\begin{equation}
\tr(P_+ \Lambda(a_+))-\tr(P_+\Lambda(a_-))= \tr(P_+\Lambda(a_+)),
\end{equation} 
which implies that $\tr(P_+\Lambda(a_-))=0$, and by the same argument $\tr(P_-\Lambda(a_+))=0$. Since
$0=\tr(P_+\Lambda(a_-))=||P_+\sqrt{\Lambda(a_-)}||_2^2$, we have that $P_+\Lambda(a_-)=0$ and $P_-\Lambda(a_+)=0$; in particular, it follows that $\Lambda(a_+)=P_+\Lambda(a_+)$, which in turn implies
\begin{equation}
a_+=P_+a=P_+( \Lambda(a_+)-\Lambda(a_-))=\Lambda(a_+),
\end{equation}
from which we can conclude that $\Lambda(a_{\pm})=a_{\pm}$.
\end{proof}

As a consequence of this result,  the set of fixed points can be spanned by positive semi-definite operators. Upon normalization, these linearly independent operators are called \emph{steady states}. 
A relevant type of steady states, which we are going to describe in  more detail in the following sections, is given by the full-rank states $\rho_{\text{ss}}>0$, which are also called \emph{faithful}.

Moreover, we say that

\begin{definition}
A PTP map $\Lambda$ is called ergodic if there exists a unique steady state $\rho_{\text{ss}}$.
\end{definition}

\begin{definition}
A PTP map $\Lambda$ is called mixing if there exists a unique steady state $\rho_{\text{ss}}$ such that 
\begin{equation}
\lim\limits_{n\rightarrow\infty} ||\Lambda^n(\rho)-\rho_{\text{ss}}||=0, 
\end{equation}
$\forall\rho\in\mathscr{S}_1^+$.
\end{definition}

Similar to the concept of mixing, in the context of a continuous evolution given by a semigroup law, we have

\begin{definition}
\label{def_relsemig}
A PTP semigroup $\{\Lambda_t\}_{t\ge 0}$ is called relaxing if there exists a unique steady state $\rho_{\text{ss}}$ such that 
\begin{equation}
\lim\limits_{t\rightarrow\infty} ||\Lambda_t(\rho)-\rho_{\text{ss}}||=0, 
\end{equation}
$\forall\rho\in\mathscr{S}_1^+$.
\end{definition}

\begin{figure}[!t]
\centering
\includegraphics[width=1\linewidth]{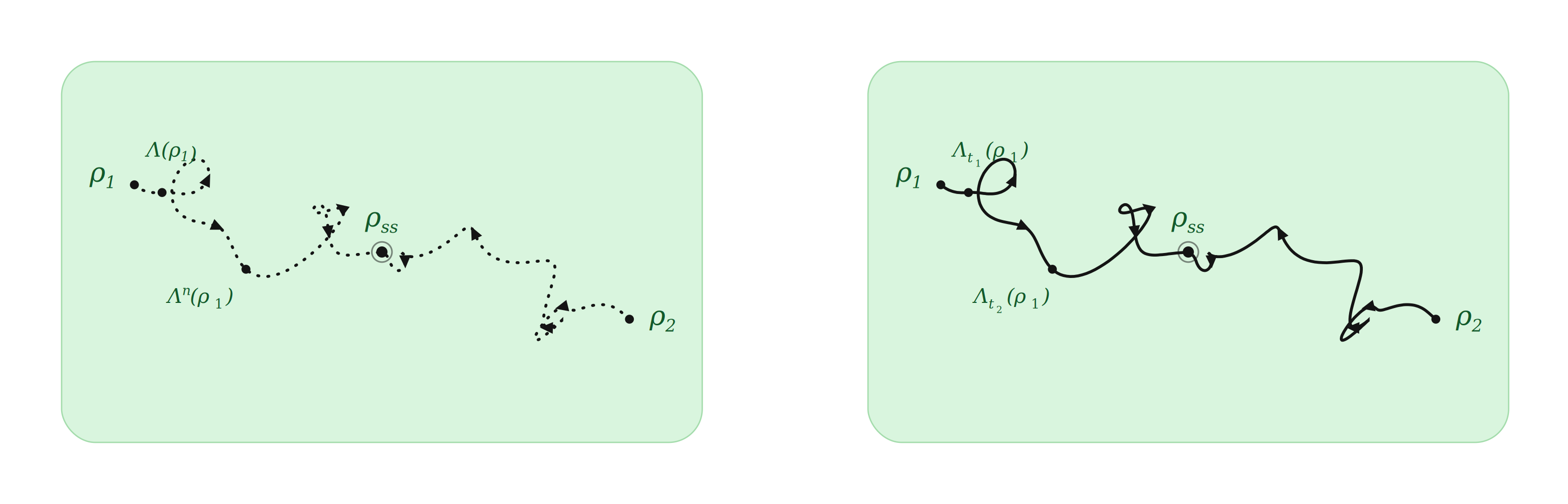}
\caption{Left figure. Representation of a mixing channel $\Lambda$; the composition of a large number of identical channels leads to a fixed point of the dynamics, no matter the initial state preparation.
Right figure. Analogous representation of a relaxing PTP semigroup $\{\Lambda_t\}_{t\ge 0}$. For $t_2>t_1$ the system approaches the steady state. In this case, the evolution is not given by a discrete composition of maps, but in contrast the dynamics is arbitrarily divisible, which means that the evolution follows a continuous path in the space of states.}
\label{fig_mixing_relax}
\end{figure}

Clearly, a relaxing semigroup (or a mixing map) is also ergodic. 
Ergodicity itself, however, does not guarantee in general the absence of nonstationary peripheral modes, which represents a necessary and sufficient condition for relaxation.

Nevertheless, we observe that the definition of ergodicity is actually linked to the familiar concept of ergodic average in statistical mechanics. In particular, one can easily show that (\cite{Ingarden1975, Rivas2012})

\begin{proposition}
Let $\{\Lambda_t=e^{t\mathcal{L}}\}_{t\ge 0}$ be a PTP semigroup (i.e. $\mathcal{L}$ need not be in the GKLS form). Then $\rho_{\infty}=\lim\limits_{T\rightarrow \infty} \frac{1}{T}\int\limits_0^T dt \Lambda_t(\rho)$ is a steady state (ergodic average), $\forall\rho\in\mathscr{S}_1^+$.
\end{proposition}

\begin{proof}
Let us consider $\rho(t)=\Lambda_t(\rho)$. First, we observe that the limit $\lim\limits_{T\rightarrow \infty} \frac{1}{T}\int\limits_0^T dt \rho(t)$ gives a well-defined operator, as one can easily check from the decomposition of $\rho(t)$ via the Jordan form in Eq.\eqref{eq_blockdiag_map}.
To prove the thesis, we just need to notice that
\begin{equation}
\mathcal{L}\Big(\frac{1}{T}\int\limits_0^T dt\rho(t)\Big)=\frac{1}{T}\int\limits_0^T dt \frac{d}{dt}\rho(t)=\frac{1}{T}(\rho(T)-\rho(0)),
\end{equation}
which implies  
\begin{equation}
\lim\limits_{T\rightarrow \infty}\Big|\Big|\mathcal{L}\Big(\frac{1}{T}\int\limits_0^T dt\rho(t)\Big)\Big|\Big|_1\le \frac{1}{T} (||\rho(T)||_1+||\rho(0)||_1)\le \frac{2}{T}||\rho(0)||_1 \stackrel{T\rightarrow \infty}{\longrightarrow} 0,
\end{equation}
thus, by continuity, $\lim\limits_{T\rightarrow \infty}\mathcal{L}\Big(\frac{1}{T}\int\limits_0^T dt\rho(t)\Big)=\mathcal{L}\Big(\lim\limits_{T\rightarrow \infty}\frac{1}{T}\int\limits_0^T dt\rho(t)\Big)=0$. Moreover, the fact that $\rho_{\infty}$ is a proper state can be easily checked.
\end{proof}

If the semigroup is ergodic, the unique steady state is exactly given by the ergodic average $\rho_{\infty}$. Hence, ergodicity can be regarded as a weaker form of relaxation.

Finally, we devote our attention to the set of nonstationary peripheral modes, which have been the object of several works in the literature (as for instance Refs. \cite{Baumgartner2008,  Burgarth2013, Wolf2012, Buca2022}). For our purpose, we will simply focus on CPTP maps and the following result (\cite{Burgarth2007, Burgarth2013})

\begin{theorem}
\label{th_burgarth}
Let $\Lambda:\mathscr{B}\rightarrow \mathscr{B}$ be a CPTP map with Kraus set $\{K_n\}_{n}$. Let $\lambda\in \Sp(\Lambda)$ be a peripheral eigenvalue  and $X\in \mathscr{B}$ such that $\Lambda(X)=\lambda X$. If  $X=U|X|$ represents the (right) polar decomposition of $X$, with $U$ unitary operator, then $|X|\in F_{\Lambda}$ and $K_{n}U|X|=\lambda U K_{n}|X|$, $\forall n$. 
\end{theorem}
\begin{proof}
From $\Lambda(U|X|)=\lambda U|X|$, we have that $|X|=\lambda^*\sum\limits_n (U^{\dagger}K_n U)|X|K_n^{\dagger}$. Let $A_n=\lambda |X|^{1/2}U^{\dagger}K_n^{\dagger}U$ and $B_n=|X|^{1/2}K_n^{\dagger}$, we have the following chain of inequalities
\begin{equation}
\label{ineq_chain}
\begin{aligned}
\tr(|X|)&=|\sum\limits_n (A_n,B_n)_{\text{HS}}| \\
&\le \sum\limits_n || A_n||_2 || B_n||_2 \\
&\le \sqrt{\sum\limits_n || A_n||_2^2}\sqrt{\sum\limits_n || B_n||_2^2} \\
&=\sqrt{\tr(\Lambda(U|X|U^{\dagger}))}\sqrt{\tr(\Lambda(|X|))}=\tr(|X|),
\end{aligned}
\end{equation}
where we first used the Cauchy-Schwarz inequality on the operator space $\mathscr{B}$ and then we used again the Cauchy-Schwarz inequality onto the Euclidean space $\mathbb{R}^N$, with respect to the vectors $\underline{v}=(||A_1||_2, ..., ||A_N||_2)^T$ and $\underline{w}=(||B_1||_2, ..., ||B_N||_2)^T$. But, due to the equality, this means that both Cauchy-Schwarz inequalities are saturated, thus there exist constants $\alpha_n\in \mathbb{C}$, $\beta \in \mathbb{R}$ such that $B_n=\alpha_n A_n$ and $\underline{w}=\beta\underline{v}$, which in turn implies that $|\alpha_n|=|\beta|$ is independent of $n$. We also notice that the collapse of the inequality chain in Eq.\eqref{ineq_chain} additionally implies that $(A_n,B_n)_{\text{HS}}=|(A_n,B_n)_{\text{HS}}|=||A_n||_2 ||B_n||_2$, for all $n$.
Moreover, from the TP property it easily follows that $||A_n||_2=||B_n||_2$, i.e. $|\beta|=1$. 

Combining these properties together, it clearly follows that 
\begin{equation}
||A_n-B_n||_2^2=||A_n||_2^2+||B_n||_2^2- 2\Re(A_n,B_n)_{\text{HS}}=0,
\end{equation}
i.e. $\alpha_n=1$, $\forall n$.

Thus, we obtain the condition
$ K_{n}U|X|=\lambda U K_{n}|X|$, $\forall n$, from which we can derive
\begin{equation}
\Lambda(|X|)=\sum\limits_n K_n|X|K_n^{\dagger}= \lambda^{*}U^{\dagger}\Lambda(X)=|X|.
\end{equation}

\end{proof}

We notice that the same result can be proved if one considers instead  the (left) polar decomposition $X=|X^{\dagger}|V$ for $V$ unitary (see Ref. \cite{Burgarth2007}), which easily implies 
\begin{corollary}
\label{corollary_ergodicperiph}
Let $\Lambda:\mathscr{B}\rightarrow \mathscr{B} $ be an ergodic CPTP map and let $X$ be an eigenoperator corresponding to a peripheral eigenvalue $\lambda$, then $X$ is a normal operator.
\end{corollary}
\begin{proof}
This simply follows from the fact that both $|X|=\sqrt{X^{\dagger}X}$ and $|X^{\dagger}|=\sqrt{X X^{\dagger}}$ must be proportional to the unique steady state.
\end{proof}

\subsection{\label{sec_irremaps}Irreducibility of positive maps}

In this section, we will introduce the concept of \emph{irreducibility} for positive maps. There exist two nonequivalent definitions, one due to Davies (\cite{Davies1970}) and the other one to Evans (\cite{Evans1977}).

\begin{definition}
\label{def_irrDavies}
Let $\Lambda:\mathscr{B}\rightarrow \mathscr{B}$ be a positive map and let $P:\mathscr{H}\rightarrow\mathscr{H}$ be an orthogonal projector. We say that $P$ reduces $\Lambda$ if $\Lambda(P XP)=P\Lambda(PXP)P$, $\forall X\in\mathscr{B}$. If the only projectors that reduce $\Lambda$ are $P=0,1_H$, then we say that $\Lambda$ is Davies-irreducible.
\end{definition}

The concept of reducibility in the sense of Davies is related to the existence of an invariant subspace generated by a non-trivial projector $P$. Such a subspace will be denoted by $P\mathscr{B}P$, to indicate that it is made of operators $X$ in the form $X=PXP$. 

Starting from the following result (\cite{Evans1978}), we can explore now  the consequences of irreducibility:
\begin{lemma}
\label{lemma_Eva}
Let $\Lambda: \mathscr{B}\rightarrow\mathscr{B}$ be a positive map, with $N=\dim\mathscr{H}$. The following statements are equivalent:
\begin{enumerate}
    \item $\Lambda$ is Davies-irreducible;
    \item $(1_B+ \Lambda)^{N-1}(X)>0$, $\forall X\ge 0$  ($X\neq 0$).
\end{enumerate}
\end{lemma}

\begin{proof}

$1\Rightarrow 2$. Let us consider a non-zero $X\ge 0$, then $\Lambda(X)\ge 0$. Clearly, if $X>0$, then also $(1_B+\Lambda)(X)>0$, so let us assume that $X$ has a non-trivial kernel.
If $\psi\in\ker((1_B+\Lambda)(X))$, then $\langle\psi|X|\psi\rangle=-\langle\psi|\Lambda(X)|\psi\rangle=0$, since both $\Lambda(X),X\ge 0$; but, this means that $\psi\in \ker(X)$, namely $\ker((1_B+\Lambda)(X))\subseteq \ker (X)$. We want to show that the inclusion cannot be attained, namely $\ker((1_B+\Lambda)(X))\subset \ker (X)$. To prove this, assume $\ker((1_B+\Lambda)(X))= \ker (X)$, which implies for the supports that $\supp (\Lambda(X))\subseteq\supp(X)$. Now, let us consider the projector $P$ onto the support of $X$, then one has $\Lambda(P\mathscr{B}P)\subseteq P\mathscr{B}P$, i.e. $\Lambda(PYP)=P\Lambda(PYP)P$, for any $Y\in\mathscr{B}$. However, due to irreducibility this can happen only if $P=1_H,0$, namely $X>0$ or $X=0$, which is a contradiction. Hence, inclusion is not possible and the application of $(1_B+\Lambda)$ reduces the dimension of the kernel. Since $\dim\ker(X)\le N-1$,  the application of $(1_B+\Lambda)^{N-1}$ completely reduces the nullity to zero.

$2\Rightarrow 1$. Now let us assume that $\Lambda$ is reduced by some $P\neq 0, 1_H$, then if $X\ge 0$ and non-zero, with $X\in P\mathscr{B}P$, $(1_B+\Lambda)^{N-1}(X)\in P\mathscr{B}P$. However, since $P\neq 1_H$, if  $|\psi\rangle=(1_H-P)|\psi\rangle\coloneqq P_{\perp}|\psi\rangle$ we clearly have $(1_B+\Lambda)^{N-1}(X) |\psi\rangle=0$; hence,  $\ker((1_B+\Lambda)^{N-1}(X))$ is non-trivial, which is a contradiction.
\end{proof}

This lemma can be utilized to link the properties of irreducibility and ergodicity.

\begin{theorem}
\label{th_irred_faithfulstate}
Let $\Lambda: \mathscr{B}\rightarrow\mathscr{B}$ be a PTP map. The following statements are equivalent:
\begin{enumerate}
    \item $\Lambda$ is Davies-irreducible;
    \item there exists a unique steady state $\rho_{\text{ss}}$, which is also full-rank.
\end{enumerate}
\end{theorem}

\begin{proof}

$1\Rightarrow 2$. We consider a Davies-irreducible map $\Lambda$ and let $\rho_{\text{ss}}$ be a fixed point, then because of Proposition \ref{prop_burg} we can choose $\rho_{\text{ss}}\ge 0$. Now given that  $(1_B+\Lambda)^{N-1}$ and $(\Lambda-1_B)$ commute, we have that
\begin{equation}
0=(1_B+\Lambda)^{N-1}(\Lambda-1_B)(\rho_{\text{ss}})=(\Lambda-1_B)(1_B+\Lambda)^{N-1}(\rho_{\text{ss}}),
\end{equation}
hence $(1_B+\Lambda)^{N-1}(\rho_{\text{ss}})$ is also a fixed point and it is full-rank, due to Lemma \ref{lemma_Eva}. But $(1_B+\Lambda)^{N-1}(\rho_{\text{ss}})=2^{N-1}\rho_{\text{ss}}$, hence $\rho_{\text{ss}}>0$. Now we want to prove the uniqueness. Let us assume that there exist $\rho_1,\rho_2$ which are linearly independent, full-rank fixed points. We can always find some $\alpha\neq 0$ such that $\sigma=\rho_1+\alpha\rho_2\ge 0$ and in particular has non-trivial kernel. But then, by the same argument either $(1_B+\Lambda)^{N-1}(\sigma)>0$, thus $\sigma$ must be full-rank, or $\sigma=0$, thus the fixed points are linearly dependent, which is a contradiction. 

$2\Rightarrow 1$. Let $\Lambda(\rho_{\text{ss}})=\rho_{\text{ss}}>0$ be the unique steady state. Let us assume that there exists a projector $P\neq 0,1_H$ such that $\Lambda(P\mathscr{B}P)\subseteq P\mathscr{B}P$, then the restriction of the map to the subspace $P\mathscr{B}P$ implies that there must exist a fixed point $\Lambda(\sigma)=\sigma$, with $\sigma\in P\mathscr{B}P$. But then, since $\rho_{\text{ss}}$ is the unique full-rank steady state, either $P=1_H$ and $\sigma=\rho_{\text{ss}}$ or $P=0$, which is a contradiction.
\end{proof}

The theorem actually holds for positive maps which are not TP, provided that one replaces $\lambda=1$ with the spectral radius. Therefore, for PTP maps this theorem links Davies irreducibility to the existence of a unique faithful steady state.

Interestingly, this result resembles a well-known connection between the \emph{Perron-Frobenius theorem} (\cite{Perron1907, Frobenius1912}) and the ergodic property of \emph{Markov chains}.
We will provide  just a brief idea of such a link, whereas more details can be found in any introductory textbook on Markov chains, such as Ref.  \cite{GrimmettStirzaker2001}.

\begin{definition}
Let $\{X_n\}_{n=0,...,\infty}$ be a sequence of random variables on a probability space, where $X_n$ takes values on a countable set of states $S=\{s_1,...,s_d\}$ and we assume $d$ finite here. If the Markov property holds, namely
\begin{equation}
\text{Pr}(X_{n}=s_n|X_{n-1}=s_{n-1},...,X_0=s_0)=\text{Pr}(X_{n}=s_n|X_{n-1}=s_{n-1}),
\end{equation}
for all states $s_n,s_{n-1},...,s_0\in S$, we call the sequence a discrete Markov chain.
\end{definition}
It is possible to show that the chain is completely described by the transition probabilities $\mathcal{P}_{ij}(n)=\text{Pr}(X_{n+1}=s_i |X_n=s_j)$, at each step $n$. In particular, if $\mathcal{P}_{ij}(n)$ is independent of $n$, the chain is called \emph{homogeneous} and the transition probabilities form the stochastic matrix $\mathcal{P}$.
In the description of the chain dynamics, one is essentially interested in studying the network properties of the states $s_i$. In particular,  the chain is called irreducible if each state $s_i$ can be reached from any state $s_j$ after a certain number of steps, which means that for each pair $(i,j)$ there exists an integer $N\coloneqq N_{ij}\ge 0$ such that $\text{Pr}(X_N=s_i |X_0=s_j)>0$, or in the homogeneous case that $(\mathcal{P}^N)_{ij}>0$. Notice that such an integer does depend in general on the choice of states $s_i,s_j$.

By Perron-Frobenius theorem, one can prove that the nonnegative real matrix $\mathcal{P}$ of an irreducible chain has a unique eigenvalue  $\lambda=1$, with corresponding Perron eigenvector $\underline{\pi}=(\pi_1,...,\pi_d)^T$ with $\pi_i>0$ (see Ref. \cite{GrimmettStirzaker2001}). A direct consequence of this result is that the spectrum of the transition matrix is characterized by a unique  eigenvalue $\lambda=1$, a set of $h-1$ nonstationary peripheral modes given by the remaining $h$-th complex roots of unity (i.e., excluding $1$), where $h$ is an integer denoting the period of the chain, and a remaining set of eigenvalues with $|\lambda|<1$. The resemblance with the results presented so far is clear. The Perron eigenvector, which has strictly positive entries, represents the unique faithful steady state in Theorem \ref{th_irred_faithfulstate} (such a Markov chain is, in fact, called ergodic), whereas the irreducibility of the chain is related to the absence of closed subsets of states in $S$ from which the chain cannot "escape" once it entered them, that are the analogous of the subspaces $P\mathscr{B}P$ in Definition \ref{def_irrDavies}.

This connection should not be surprising, given that (\cite{Kossakowski1972, ZhangY2024})
\begin{proposition}
Let $\Lambda: \mathscr{B}\rightarrow \mathscr{B}$ be a PTP map, for any orthonormal basis $\{|j\rangle\}_{j=1,...,N}$ in $\mathscr{H}$ there exists a homogeneous Markov chain with state space $S=\{j\}_{j=1,...,N}$ and transition matrix
\begin{equation}
\mathcal{P}_{ij}=\langle i|\Lambda(|j\rangle\langle j|)|i\rangle.
\end{equation}
\end{proposition}
\begin{proof}
One just needs to check that the transition matrix is a proper stochastic matrix, which easily follows from the PTP property. 
\end{proof}

This rich interrelation between the theory of classical Markov chains and quantum channels is actually the subject of several studies in the literature, including for instance the topic of open quantum walks  (\cite{Attal2012,Carbone2016, Mousset2025}).

We can address now the problem of characterizing the consequences of Davies reducibility of a linear map $\Lambda$.  
In general, any projector $P$ onto the underlying Hilbert space of pure states  induces a decomposition of the operator space $\mathscr{B}$ into subspaces $P_i\mathscr{B}P_j$, with $P_i\in \{P,P_{\perp}\}$, via the simple identity  $X=(P+P_{\perp})X (P+P_{\perp})=\sum\limits_{i,j}P_i XP_j$. If $P$ reduces $\Lambda$ in the sense of Davies, the "dynamical flow" among the sectors of the partition $\mathscr{B}=P \mathscr{B}P\oplus P \mathscr{B}P_{\perp}\oplus P_{\perp} \mathscr{B}P\oplus P_{\perp} \mathscr{B}P_{\perp}$ exhibits specific constraints, which we are going to discuss in the following (see also Refs.\cite{Baumgartner2007, Baumgartner2008, Baumgartner2012}):

\begin{enumerate}
\item \emph{Linear map}. If only linearity is considered, we simply have the invariant subspace property $\Lambda(P\mathscr{B}P)\subseteq P\mathscr{B}P$, hence there is no flow outside of such a subspace. On the other hand, the other subspaces can be generally connected via the evolution, in the sense that $\Lambda(P XP_{\perp})$,  $\Lambda(P_{\perp} XP)$, and $\Lambda(P_{\perp} XP_{\perp})$ can have support onto the whole space.

\item \emph{Positive map}. Definition \ref{def_irrDavies} already incorporates the positivity property, which implies a further constraint on the dynamics between subspaces. In particular, we have

\begin{proposition}
\label{prop_davies_pos}
Let $\Lambda$ be a positive map and let $P$ be a projector that Davies-reduces $\Lambda$, then $P_{\perp}\Lambda(X)P_{\perp}$  for all $X\in P\mathscr{B}P_{\perp}, P_{\perp}\mathscr{B}P$.
\end{proposition}

\begin{proof}
Let $|\psi\rangle\in P(\mathscr{H})$ and $|\phi\rangle\in P_{\perp}(\mathscr{H})$, then due to the reducibility property we have that
\begin{equation}
0=\langle\phi|\Lambda(|\psi\rangle\langle\psi|)|\phi\rangle=\langle\psi|\Lambda^{\ddagger}(|\phi\rangle\langle\phi|)|\psi\rangle=||\sqrt{\Lambda^{\ddagger}(|\phi\rangle\langle\phi|)}|\psi\rangle ||_H^2,
\end{equation}
thus $\sqrt{\Lambda^{\ddagger}(|\phi\rangle\langle\phi|)}|\psi\rangle=0 $, which implies that $\Lambda^{\ddagger}(|\phi\rangle\langle\phi|)P=0$, and for Hermiticity preserving property is also $P\Lambda^{\ddagger}(|\phi\rangle\langle\phi|)=0$. Therefore, if $X=P X P_{\perp}$ or $X=P_{\perp} X P$, we have that $\tr(X\Lambda^{\ddagger}(|\phi\rangle\langle\phi|) )=0$, which means that $\langle\phi|\Lambda(X)|\phi\rangle=0$, for all $|\phi\rangle\in P_{\perp}(\mathscr{H})$. Finally, utilizing the polarization identity 
\begin{equation}
\langle\phi_1|\phi_2\rangle=\frac{1}{4}\Big( ||\phi_1+\phi_2||^2-||\phi_1-\phi_2||^2-\imath||\phi_1+\imath\phi_2||^2+\imath||\phi_1-\imath\phi_2||^2 \Big)
\end{equation}
one can show that $\langle\phi_1|\Lambda(X)|\phi_2\rangle=0$ for every $|\phi_1\rangle,|\phi_2\rangle \in P_{\perp}(\mathscr{H}) $, which implies that $P_{\perp}\Lambda(X)P_{\perp}=0$, $\forall X \in P \mathscr{B} P_{\perp}$ or $P_{\perp} \mathscr{B} P$.
\end{proof}

Therefore, positivity already prevents contributions stemming from the "off-diagonal" subspaces  $ P\mathscr{B}P_{\perp}$ and $P_{\perp}\mathscr{B}P$ from transferring towards the $P_{\perp}\mathscr{B}P_{\perp}$ subspace. 
It is still possible, however, the reversed path, as well as the flow between $ P\mathscr{B}P_{\perp}$ and $P_{\perp}\mathscr{B}P$; a clear example is given by the transposition map, which is positive and trace-preserving, and $ (PXP_{\perp})^T= P_{\perp}X^TP$.

\item \emph{CP map}. Moving now to the specialized case of quantum channels, we can leverage the Kraus decomposition to prove additional constraints (see for instance Refs.\cite{Wolf2012, ZhangY2024}).

\begin{proposition}
\label{prop_cpdaviesred}
Let $\Lambda$ be a CP map with Kraus operators $\{K_n\}_n$ and $P$ a projector. Then, $P$ Davies-reduces $\Lambda$ if and only if $P_{\perp}K_n P=0$, $\forall n$.
\end{proposition}
\begin{proof}
If $P_{\perp}K_n P=0$, $\forall n$, it follows that $\Lambda(PXP)=\sum\limits_n K_n PXPK_n^{\dagger}=\sum\limits_n PK_n PXPK_n^{\dagger}P$, hence the subspace $P\mathscr{B}P$ is $\Lambda$-invariant. On the other hand, if $P$ reduces $\Lambda$, then \begin{equation}
0=P_{\perp}\Lambda(P)P_{\perp}=0=\sum\limits_{n} (P_{\perp}K_nP)(P_{\perp}K_nP)^{\dagger},
\end{equation}
which clearly means that $P_{\perp}K_nP=0$, for all $n$.
\end{proof}

The connection between Davies reducibility and the Kraus structure is explicitly established in the proof of Proposition 4.2 of Ref.\cite{ZhangY2024}.

In terms of the dynamical flow among subspace, from $P_{\perp}K_n P=0$ it is not difficult to show that
\begin{equation}
\begin{aligned}
\Lambda(PXP_{\perp}) &=P\Lambda(PXP_{\perp})P+P\Lambda(PXP_{\perp})P_{\perp}, \\
\Lambda(P_{\perp}XP) &=P\Lambda(P_{\perp}XP)P+P_{\perp}\Lambda(P_{\perp}XP)P, \\
\Lambda(P_{\perp} XP _{\perp}) &=P\Lambda(P_{\perp} XP _{\perp})P +P\Lambda(P_{\perp} XP _{\perp})P _{\perp} +P _{\perp}\Lambda(P_{\perp} XP _{\perp}) P+P _{\perp}\Lambda(P_{\perp} XP _{\perp})P _{\perp}.
\end{aligned}
\end{equation}
Specifically, in contrast to the sole requirement of positivity, CP additionally forbids the flow between the "off-diagonal" subspaces. For a CPTP map, the contribution from either off-diagonal sector to $P\mathscr{B}P$ must be traceless; in particular, if P has rank one, one can show that this contribution vanishes.

Furthermore, the latter result can be used to show that invariant subspaces are generated by steady states (\cite{Wolf2012}):
\begin{proposition}
\label{prop_invsub}
Let $\Lambda$ be a CPTP map with Kraus operators $\{K_n\}_n$ and let $\rho_{\text{ss}}\ge 0$ be a steady state. Then the projector $P$ onto the support of $\rho_{\text{ss}}$ reduces $\Lambda$ in the sense of Davies.
\end{proposition}
\begin{proof}

From $\rho_{\text{ss}}=\Lambda(\rho_{\text{ss}})=\sum\limits_n K_n\rho_{\text{ss}}K_n^{\dagger}$, we have that
\begin{equation}
0=P_{\perp}\rho_{\text{ss}}P_{\perp}=\sum\limits_n P_{\perp}K_n \sqrt{\rho_{\text{ss}}} (P_{\perp}K_n \sqrt{\rho_{\text{ss}}})^{\dagger},
\end{equation} 
which implies that $P_{\perp}K_n \sqrt{\rho_{\text{ss}}}=0$, and thus $P_{\perp}K_n P=0$, $\forall n$. But then, Proposition \ref{prop_cpdaviesred} implies that $P$ generates an invariant subspace.
\end{proof}

We observe that, in general, it is not true that also the orthogonal projector generates an invariant subspace, i.e. $\Lambda(P_{\perp}XP_{\perp})=P_{\perp}\Lambda(P_{\perp}XP_{\perp}) P_{\perp}$. In fact, if this were true, the restriction of the quantum channel to such a subspace would imply the existence of a fixed point with support on $P_{\perp}(\mathscr{H})$. But this in turn would mean that, for any fixed point $\rho_{\text{ss}}$ which is not full-rank, there always exists another fixed point $\rho_{\text{ss}}^{(\perp)}$ with orthogonal support. In other words, this would imply that a CPTP map cannot have a unique fixed point that is not full-rank, which is clearly not true. A simple counterexample is a qubit GKLS dynamics with generator $\mathcal{L}(\cdot )=\gamma(\sigma_-\cdot\sigma_+ -\frac{1}{2}\{\sigma_+\sigma_-,\cdot\})$.
\end{enumerate}

\begin{figure}[!t]
\centering
\includegraphics[width=1\linewidth]{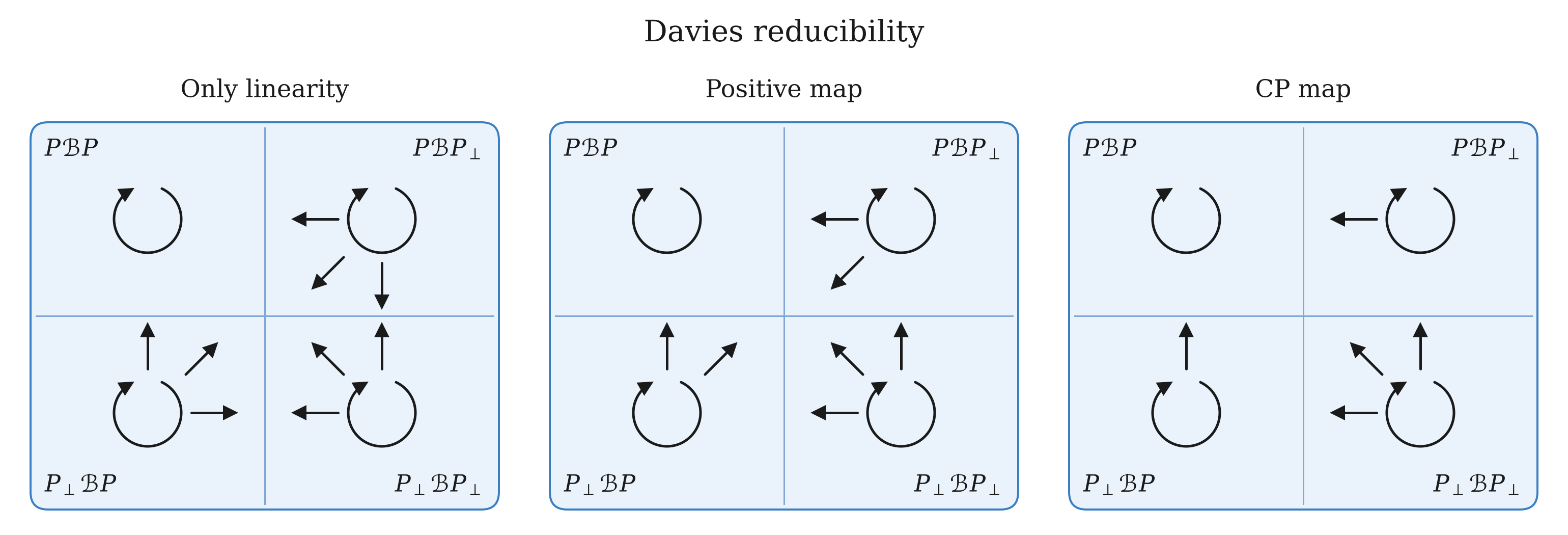}
\caption{Decomposition of the operator space $\mathscr{B}$ induced by the projector $P$. The arrows denote the directions of the "dynamical flow" resulting by the application of the map $\Lambda$ onto operators belonging to a given subspace $P_i\mathscr{B}P_j$, for $P_i\in \{P, P_{\perp}\}$, assuming that $P$ reduces $\Lambda$ in the sense of Davies.
Left panel: when only the linear property of the map is taken into account, the constraint is just that provided by the invariance of the $P\mathscr{B}P$ subspace. On the other hand, if for instance $X\in P\mathscr{B}P_{\perp}$, then $\Lambda(X)$ can spread across all four different subspaces. 
Central panel: if positivity is included, then there cannot be any flow from the "off-diagonal" subspaces $P\mathscr{B}P_{\perp}$, $P_{\perp}\mathscr{B}P$ towards $P_{\perp}\mathscr{B}P_{\perp}$, as shown in Proposition \ref{prop_davies_pos}.
Right panel: the CP condition additionally forbids any link between the "off-diagonal" subspaces, as a result of Proposition \ref{prop_cpdaviesred}.}
\label{fig_davies_scheme}
\end{figure}

A summary of the evolution flow between the different subspaces is shown in Fig. \ref{fig_davies_scheme}.

We can introduce now the other notion of irreducibility due to Evans

\begin{definition}
Let $\Lambda:\mathscr{B}\rightarrow \mathscr{B} $ be a PTP map and let $P:\mathscr{H}\rightarrow\mathscr{H}$ be an orthogonal projector. We say that $P$ reduces $\Lambda$ in the sense of Evans if $P$ is a fixed point of the adjoint map $\Lambda^{\ddagger}$, i.e. $\Lambda^{\ddagger}(P)=P$.  If $P=0,1_H$ are the only projectors which are also fixed points, then we say that $\Lambda$ is  Evans-irreducible.
\end{definition}

For a continuous evolution given by a (C)PTP family $\{\Lambda_t\}_{t\ge0 }$ (or, in the unitary case, also for $t\in \mathbb{R}$), the dual family of P unital maps $\{\Lambda_t^{\ddagger}\}_{t\ge 0}$ describes the evolution in the Heisenberg picture. In this case, any fixed point represents an operator that does not change during the evolution, namely a \emph{conserved quantity}. In particular, the concept of reducibility according to Evans is largely related to the presence of certain \emph{strong symmetries} associated with conserved operators. 
For an in-depth discussion on the role of symmetries and their connection to conserved quantities, see for instance Refs. \cite{Baumgartner2007, Baumgartner2008, Albert2014, Albert2019}.

Finally, we conclude the section pointing out the relation between Davies and Evans definitions, in the special case of CP maps. This is given by the following result:
\begin{theorem}
\label{th_evansdaviescp}
Let $P:\mathscr{H}\rightarrow \mathscr{H}$ be a non-trivial projector. Let $\Lambda:\mathscr{B}\rightarrow\mathscr{B}$ be a CPTP map with Kraus decomposition $\{K_n\}_n$. If $P$ reduces $\Lambda$ in the sense of Evans, then $[P,K_n]=0$, $[P,K_n^{\dagger}]=0$, $\forall n$, and in particular $P$ reduces $\Lambda$ in the sense of Davies.
\end{theorem}

\begin{proof}
Let $\Lambda^{\ddagger}$ be the adjoint map.
From $\Lambda^{\ddagger}(P)=\sum\limits_n K_n^{\dagger}P K_n=P$,  we obtain the chain of equalities
\begin{equation}
P=P^2=\Lambda^{\ddagger}(P)P=P\Lambda^{\ddagger}(P),
\end{equation}
from which one can easily see that $\sum\limits_n [K_n,P]^{\dagger}[K_n,P]=0$. The latter identity implies that $[K_n,P]=0$, and in turn $[K_n^{\dagger},P]=0$, $\forall n$. But then, we also have that
\begin{equation}
\Lambda(PXP)=\sum\limits_n K_nPX PK_n^{\dagger}=P\sum\limits_n K_nPX PK_n^{\dagger}P,
\end{equation}
$\forall X\in\mathscr{B}$, which proves the thesis.
\end{proof}

\begin{figure}[!t]
\centering
\includegraphics[width=1\linewidth]{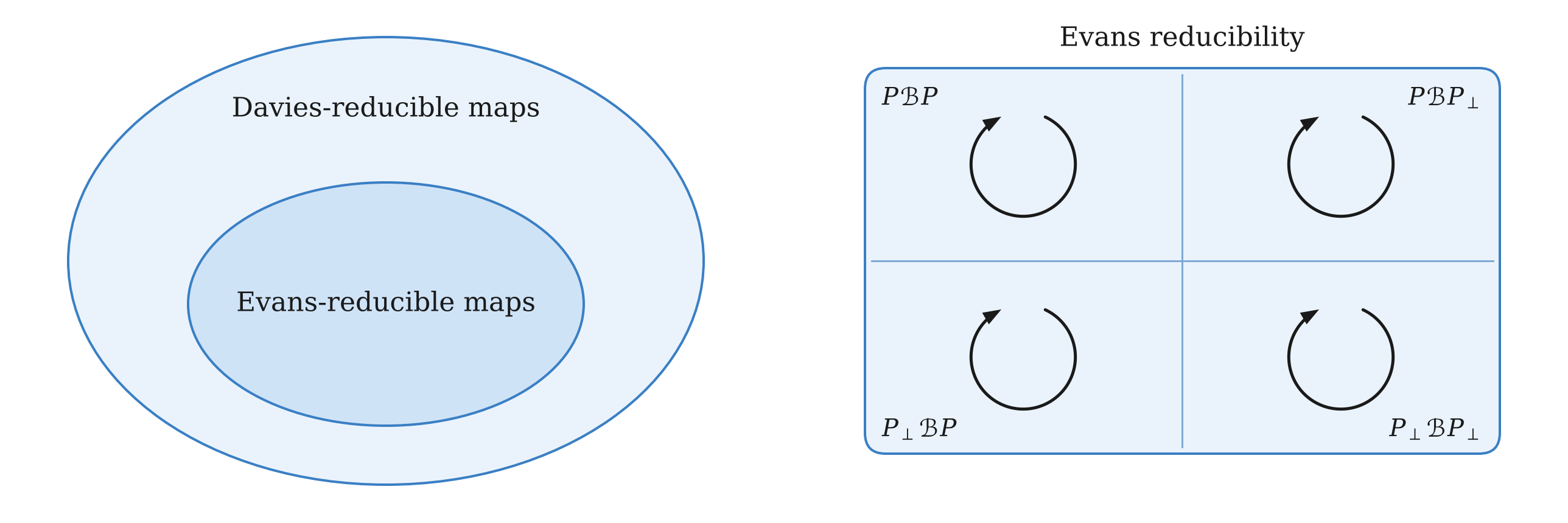}
\caption{Representation of Evans-reducible maps. Right panel: if $P$ is a conserved projector, then there is no dynamical flow between different sectors of the operator space, i.e. each subspace $P_i\mathscr{B}P_j$ for $P_i\in \{P,P_{\perp}\}$ is invariant under the application of $\Lambda$,  and an operator belonging to any subspace can neither  "escape" nor "enter" any of the other subspaces. }
\label{fig_evans_scheme}
\end{figure}

We notice that the latter theorem strengthens the structure imposed on the Kraus operators by the result in Proposition \ref{prop_cpdaviesred}, as Evans reducibility implies that $P_{\perp}K_n P=PK_n P_{\perp}=0$, $\forall n$; as a consequence, one can see that each subspace $P_i \mathscr{B}P_j$ is invariant, namely $\Lambda(P_i \mathscr{B}P_j)\subseteq P_i \mathscr{B}P_j$, as schematically represented in Fig. \ref{fig_evans_scheme}. 

At the same time, we also observe that if $\Lambda^{\ddagger}(P)=P$ then also $\Lambda^{\ddagger}(P_{\perp})=P_{\perp}$,
and in particular the restriction of $\Lambda$ to the subspaces $P\mathscr{B}P$ and $P_{\perp}\mathscr{B}P_{\perp}$ entails the existence of at least two steady states with orthogonal supports, unlike the analysis  following Proposition \ref{prop_invsub}.

Further implications of the aforementioned properties have been extensively analyzed in Refs. \cite{Baumgartner2007, Baumgartner2008}.

Finally, since "$\Lambda$ is Evans-reducible" $\Rightarrow$ "$\Lambda$ is Davies-reducible", we clearly have that
\begin{corollary}
If $\Lambda$ is Davies-irreducible, then $\Lambda$ is Evans-irreducible.
\end{corollary}

The converse is actually not true in general. In particular, we stress that if $\Lambda$ is Evans-irreducible, this only means that there are no conserved projectors, while multiple steady states can still be present.

An example related to the two concepts of reducibility is discussed in Section \ref{ex_daviesevans}.

\subsection{\label{sec_irralg}Some notions on operator algebras}

In this section, we will provide some essential concepts related to operator algebras, which will be useful in the coming section. 

Briefly, we recall that an (associative) algebra is a vector space equipped with a bilinear product (see Ref.  \cite{Lang1987} for more details on the properties required). In our case, the vector space of interest will be the space $\mathscr{B}$ of operators onto a finite-dimensional Hilbert space $\mathscr{H}$. The bilinear product is nothing but the composition of operators, which corresponds to matrix multiplication when such operators are expressed with respect to any given basis.

For our purposes, we are mostly interested in characterizing some properties of subalgebras of operators.

\begin{definition}
Let $\mathcal{C}=\{C_n\}_n\subseteq \mathscr{B}$ be a subset of operators, then we denote by $\alg(\mathcal{C})$ the (sub)algebra generated by $\mathcal{C}$, i.e. the space of arbitrary polynomials over the complex field of elements in $\mathcal{C}$. 
\end{definition}

Moreover, if an algebra contains the identity element (on $\mathscr{H}$) $1_H$, then we call it \emph{unital algebra}. Now we introduce

\begin{definition}
\label{def_comm}
Let $\mathcal{C}=\{C_n\}_n\subseteq \mathscr{B}$ be a subset of operators, we denote by
\begin{equation}
\mathcal{C}^{'}\coloneqq\{X\in\mathscr{B}|\text{ }[C_n,X]=0, \forall n\}
\end{equation}
its commutant.
\end{definition}

It is not difficult to see that the commutant set is itself an algebra:
\begin{lemma}
\label{lemma_alg1}
Let $\mathcal{C}=\{C_n\}_n$ be a subset of operators in $\mathscr{B}$, then $\mathcal{C}^{'}=\alg(\mathcal{C})^{'}$.
\end{lemma}
\begin{proof}
Since $\mathcal{C}\subset \alg(\mathcal{C})$, then $\alg(\mathcal{C})^{'}\subseteq \mathcal{C}^{'}$. Now, let $X\in \mathcal{C}^{'}$, then $[X,\alpha_nC_n+\alpha_m C_m]=0$, $\forall\alpha_n,\alpha_m\in\mathbb{C}$ and $[X,C_nC_m]=0$ as well, which implies that is also $\mathcal{C}^{'}\subseteq\alg(\mathcal{C})^{'}$.
\end{proof}

In addition, we need the following definitions

\begin{definition}
\label{def_selfadjset}
Let  $\mathcal{C}\subseteq \mathscr{B}$ be a subset of operators and let $\dagger :  \mathscr{B}\rightarrow\mathscr{B}$ the adjoint map, where $X^{\dagger}$ denotes the adjoint operator with respect to the scalar product in $\mathscr{H}$. We say that $\mathcal{C}$ is \emph{self-adjoint} if it is closed under taking adjoints, namely $\dagger( \mathcal{C})=\{C^{\dagger} | C\in\mathcal{C}\}=\mathcal{C}$.

\end{definition}

\begin{definition}
\label{def_irrset}
Let   $\mathcal{C}=\{C_n\}_{n}\subseteq \mathscr{B}$ be a subset of operators , we say that $\mathcal{C}$ is \textit{irreducible} if the only subspaces $\mathscr{W}\subseteq \mathscr{H}$ invariant under every $C_n$, i.e. $\mathcal{C}(\mathscr{W})\subseteq \mathscr{W}$ are $\{0\}$ and $\mathscr{H}$.  
\end{definition}

A fundamental result is provided by the following theorem (\cite{Burnside1905, Lam1998, LomonosovRosenthal2004})

\begin{theorem}[\textbf{Burnside}]
\label{th_burnside}  
Let $\mathscr{V}$ be a finite-dimensional complex vector space, $\mathscr{L}(\mathscr{V})$ be the set of linear operators on $\mathscr{V}$, and $\mathcal{A}\subseteq\mathscr{L}(\mathscr{V})$ a unital subalgebra. Then $\mathcal{A}$ is irreducible if and only if $\mathcal{A}=\mathscr{L}(\mathscr{V})$.
\end{theorem}

Clearly, we observe that $\mathcal{A}=\mathscr{L}(\mathscr{V})$ implies that there cannot be non-trivial invariant subspaces, whereas the converse implication represents the important part of the theorem.
Strictly speaking, if the unital algebra $\mathcal{A}=\alg(\{1_H,C_n\}_n)$ is irreducible, then the set $\{C_n\}_n$ together with the identity generates the whole set of operators via arbitrary linear combinations and multiplications.

If the unital subalgebra is also self-adjoint, the irreducibility property can be further characterized via the commutant set introduced in Definition \ref{def_comm}:
\begin{theorem}
\label{th_trivialalg}
Let $\mathscr{H}$ be a finite-dimensional complex Hilbert space and $\mathcal{A}\subseteq \mathscr{B}$ be a unital, self-adjoint subalgebra of operators. Then  $\mathcal{A}^{'}=\Span\{1_H\}$ if and only if $\mathcal{A}=\mathscr{B}$.
\end{theorem}
\begin{proof}
The "if" is trivial, so let us focus on the "only if" implication. Let $\mathcal{A}$ with trivial commutant as in the hypothesis, we assume that there exists a proper subspace $\mathscr{W}\subset \mathscr{H}$ which is invariant under the action of the algebra, i.e. $\mathcal{A}(\mathscr{W})\subseteq \mathscr{W}$. Now, for every $|\psi\rangle \in \mathscr{W}$, $|\phi\rangle \in \mathscr{W}^{\perp}$, and $X\in \mathcal{A}$, we have that
\begin{equation}
0=\langle\phi|X|\psi\rangle=\langle X^{\dagger}(\phi)|\psi\rangle,
\end{equation}
which clearly implies that the orthogonal subspace $\mathscr{W}^{\perp}$ is invariant under the action of any $X^{\dagger}$. But, since $X^{\dagger}\in \mathcal{A}$, then $\mathcal{A}(\mathscr{W}^{\perp})\subseteq \mathscr{W}^{\perp}$ as well. Now let $P, P_{\perp}$ be, respectively, the projectors onto $\mathscr{W}$ and its orthogonal complement. Then the invariance implies that $P_{\perp}X P=P X P_{\perp}=0$, namely $[P,X]=0$, for all $X\in \mathcal{A}$. Since $P\in \mathcal{A}^{'}$, then by hypothesis it must be $P=0$ or $P=1_H$, i.e. either $\mathscr{W}={0}$ or $\mathscr{W}=\mathscr{H}$, which is a contradiction. Thus, $\mathcal{A}$ must be an irreducible unital algebra and, by Theorem \ref{th_burnside} it is equal to the whole space.
\end{proof}

We notice for the condition on the commutant we can equivalently say that the commutant is isomorphic to the space of complex numbers, i.e. $\mathcal{A}^{'}\simeq \mathbb{C}$.

This result requires some observation. 
\begin{enumerate}
\item If $\mathcal{A}$ is an algebra of operators onto a finite-dimensional complex vector space, then the theory of finite-dimensional representation of groups and algebras directly provides the implication "$\mathcal{A} \text{ irreducible} \Rightarrow \mathcal{A}^{'}\simeq \mathbb{C}$", which is nothing but the Schur's lemma. The converse implication, however, requires some additional structure to be valid, namely the presence of a scalar product and the condition of self-adjointness, which is precisely the content of Theorem \ref{th_trivialalg}.
\item The self-adjoint property is also crucial. A standard counterexample is provided by the subalgebra of upper-triangular matrices, such as
\begin{equation}
\mathcal{A}=\Big\{  \begin{pmatrix}
a &b \\
0 & c
\end{pmatrix} \Big| a,b,c\in \mathbb{C} \Big\}\subset M_2(\mathbb{C}).
\end{equation}
In particular, it is easy to check that $\mathcal{A}^{'}$ is trivial, thus $\mathcal{A}^{''}=M_2(\mathbb{C})$, but clearly the algebra is not irreducible, since the subspace of vectors in the form $(\alpha,0)^T$ for $\alpha\in \mathbb{C}$ is invariant under $\mathcal{A}$.
\item Finally, we notice that Theorem \ref{th_trivialalg} implies that the bicommutant of the algebra is equal to itself, and in particular to the whole space of operators, namely $\mathcal{A}^{''}=\mathcal{A}=\mathscr{B}$. As a matter of fact, unital and self-adjoint subalgebras onto finite-dimensional complex Hilbert spaces always satisfy the first equality $\mathcal{A}^{''}=\mathcal{A}$. This result, which is the celebrated \emph{von Neumann bicommutant theorem} (\cite{Takesaki2002}), actually holds within a much broader framework of certain infinite-dimensional algebras of bounded operators known as \emph{C*-algebra}, whose discussion goes far beyond the purpose of the present tutorial (for general references, see Refs. \cite{BratteliRobinson1987, Takesaki2002}).
Getting back to our final-dimensional setting, we stress that the bicommutant theorem holds regardless of the irreducibility property, i.e.  $\mathcal{A}$ need not be the whole space; 
naturally, this is possible as long as the commutant $\mathcal{A}^{'}$ is non-trivial, otherwise Theorem \ref{th_trivialalg} would enforce  $\mathcal{A}=\mathscr{B}$ and the algebra is irreducible. A simple example is provided by the algebra of diagonal matrices, such as 
\begin{equation}
\mathcal{A}=\Big\{  \begin{pmatrix}
a & 0\\
0 & b
\end{pmatrix} \Big| a,b\in \mathbb{C} \Big\}\subset M_2(\mathbb{C}),
\end{equation}
for which $\mathcal{A}^{'}=\mathcal{A}$.
\end{enumerate}

\subsection{\label{sec_relgkls}Relaxation theorems for quantum semigroups}

So far, we have focused on the analysis of the ergodic property of positive maps. We will now turn our attention to the relevant case of quantum dynamical semigroups $\{\Lambda_t=e^{t\mathcal{L}}\}_{t\ge 0}$. In this section, it is useful to consider the following compact form for the GKLS generator 
\begin{equation}
\label{markov_eq_compactform}
\mathcal{L}(\cdot)= -\imath[H,\cdot]+\sum_{\alpha}\Big(A_{\alpha}\cdot A_{\alpha}^{\dagger}-\frac{1}{2}\Big\{A_{\alpha}^{\dagger}A_{\alpha},\cdot\Big\} \Big),
\end{equation} 
which is obtained by including the dissipation rates in the definition of jump operators, namely $A_{\alpha}\coloneqq \sqrt{\gamma_{\alpha}}L_{\alpha}$.

As already mentioned, ergodicity is not enough to guarantee full relaxation of the dynamics, since we cannot discard in principle the presence of other peripheral eigenvalues. This is not the case, however, for quantum dynamical semigroups (\cite{Schirmer2010, Wolf2012}):

\begin{theorem}
\label{th_nolimitcycl}
Let $\{\Lambda_t\}_{t\ge 0}$ be an ergodic CPTP semigroup, then $\chi_{\Lambda}=\emptyset$.
\end{theorem}

\begin{proof}
Let us assume by contradiction that $\chi_{\Lambda}\neq \emptyset$, then $\exists\varphi\neq 0$ real and $X\in\mathscr{B}$ such that $\mathcal{L}(X)=\imath\varphi X$ and $\Lambda_t(X)=e^{\imath\varphi t}X$, with $e^{\imath\varphi t}\neq 1$; for a given fixed  and sufficiently small $t$, the chosen $\varphi$ satisfies such a condition. Since the map is ergodic, Theorem \ref{th_burgarth} and following corollary imply that $X$ is a normal operator, which can be decomposed as $X=U\omega$, where $U$ is a unitary operator and $\omega\ge 0$ is the unique steady state of $\Lambda_t$. Now, utilizing the identity
\begin{equation}
\mathcal{D}(U)=\mathcal{L}^{\ddagger}(U^{\dagger}U)-\mathcal{L}^{\ddagger}(U^{\dagger})U-U^{\dagger}\mathcal{L}^{\ddagger}(U)=\sum\limits_{\alpha}[A_{\alpha},U]^{\dagger}[A_{\alpha},U],
\end{equation}
and the fact that $\mathcal{L}^{\ddagger}(U^{\dagger}U)=0$, we obtain
\begin{equation}
\begin{aligned}
\sum\limits_{\alpha}\tr(\omega^{1/2}[A_{\alpha},U]^{\dagger}[A_{\alpha},U]\omega^{1/2})&=\tr(\omega\mathcal{D}(U)) \\
&=-\tr(\omega \mathcal{L}^{\ddagger}(U^{\dagger})U)-\tr(\omega U^{\dagger}\mathcal{L}^{\ddagger}(U)) \\
&=-\tr(\mathcal{L}(X)U^{\dagger})-\tr(\mathcal{L}(X^{\dagger})U)\\
&=-\imath\varphi\tr(X U^{\dagger})+\imath\varphi\tr(X^{\dagger}U)=0,
\end{aligned}
\end{equation}
which in turn implies that $||[A_{\alpha},U]\omega^{1/2}||_2=0$, i.e. $[A_{\alpha},U]\omega=0$, $\forall\alpha$.
Now we consider 
\begin{equation}
\imath\varphi\tr(\omega^2)=\tr(X^{\dagger}\mathcal{L}(X))=\sum\limits_{\alpha}\Big(\tr(\omega U^{\dagger}A_{\alpha}U\omega A_{\alpha}^{\dagger})-\tr(\omega^2A_{\alpha}^{\dagger}A_{\alpha}) \Big),
\end{equation}
but then plugging $A_{\alpha}U\omega=U A_{\alpha}\omega$ we arrive at
\begin{equation}
\imath\varphi\tr(\omega^2)=\sum\limits_{\alpha}\Big(\tr(\omega A_{\alpha}\omega A_{\alpha}^{\dagger})-\tr(\omega^2 A_{\alpha}^{\dagger}A_{\alpha}) \Big)=\tr(\omega\mathcal{L}(\omega))=0,
\end{equation}
and thus $\varphi=0$, which is a contradiction.

\end{proof}

The equivalence between mixing and ergodic quantum channels in the specific case of pure fixed points was also proved in Ref.  \cite{Burgarth2007}  (additional results can be also found in Ref.  \cite{Burgarth2013}), whereas we refer to Section \ref{ex_ptp} for an example discussing the inequivalence for PTP semigroups.

Moreover, we can also establish a connection between the convergence in the Heisenberg picture and the relaxation of a CPTP semigroup, as provided by the following 
\begin{lemma}
\label{lemma_conv}
Let $\mathcal{L}$ be the generator of a CPTP semigroup with a unique steady state $\omega$ and $a(t)\coloneqq e^{t\mathcal{L}^{\ddagger}}(a)$, then if $\forall a\in\mathscr{B}$,
\begin{equation}
\lim\limits_{t\rightarrow\infty}a(t)=\tr(\omega a)1_H,
\end{equation}
the semigroup is relaxing, i.e. $\lim\limits_{t\rightarrow\infty}e^{t\mathcal{L}}(\rho_0)=\omega$, $\forall\rho_0 \in\mathscr{S}_1^+$.
\end{lemma}
\begin{proof}
By hypothesis we have that
\begin{equation}
\tr(a(t)\rho_0)\rightarrow \tr(\omega a)\tr(\rho_0)=\tr(\omega a),
\end{equation}
$\forall a \in\mathscr{B}$, $\forall\rho \in\mathscr{S}_1^+$. But, this implies $\tr(a(t)\rho_0)=\tr(a \rho(t))$ and since this holds $\forall a$, the thesis follows.
\end{proof}

Therefore, from now on we can focus on the analysis of the kernel of the generator $\mathcal{L}$ or its adjoint. The case that has been largely studied in the literature is related to the presence (and uniqueness) of a faithful steady state.
It turns out that this task can be formulated in terms of some suitable operator algebras.

We start from
\begin{lemma}
\label{lemma_starfix}
Let $\Lambda:\mathscr{B}\rightarrow \mathscr{B} $ be a CPTP map with a faithful steady state and let us consider $a\in \mathscr{B}$ such that $\Lambda^{\ddagger}(a)=e^{\imath\varphi }a$ for some $\varphi\in\mathbb{R}$, then  $a^{\dagger}a\in F_{\Lambda^{\ddagger}}$.
\end{lemma}
\begin{proof}
Let $\omega>0$ be a faithful steady state of $\Lambda$, and let $a\in \mathscr{B}$ as in the hypotheses, then
\begin{equation}
\tr( (\Lambda^{\ddagger}(a^{\dagger}a)- \Lambda^{\ddagger}(a^{\dagger})\Lambda^{\ddagger}(a))\omega)=\tr(\omega a^{\dagger} a - a^{\dagger}a\omega )=0.
\end{equation}
But, due to Kadison-Schwarz inequality $\Lambda^{\ddagger}(a^{\dagger}a)- \Lambda^{\ddagger}(a^{\dagger})\Lambda^{\ddagger}(a)\ge 0$, hence the only way for the trace to be zero is that $\Lambda^{\ddagger}(a^{\dagger}a)- \Lambda^{\ddagger}(a^{\dagger})\Lambda^{\ddagger}(a)=0$, namely $\Lambda^{\ddagger}(a^{\dagger}a)=a^{\dagger} a$.
\end{proof}

The first result we need is (\cite{Frigerio1977}) 
\begin{theorem}
\label{th_frig0}
Let $\mathcal{L}: \mathscr{B}\rightarrow \mathscr{B}$ be the generator of a CPTP semigroup as in Eq.\eqref{markov_eq_compactform}  and let $\mathcal{L}^{\ddagger}$ be its adjoint, then 
\begin{enumerate}
 \item $\{ H, A_{\alpha},A_{\alpha}^{\dagger}\}^{'}_{\alpha}\subseteq \ker\mathcal{L}^{\ddagger}$;
 \item If the semigroup has a faithful steady state, then $ \ker\mathcal{L}^{\ddagger}=\{ H, A_{\alpha},A_{\alpha}^{\dagger}\}^{'}_{\alpha}$.
\end{enumerate}
\end{theorem}

\begin{proof}
The first inclusion is straightforward, since by construction $\mathcal{L}^{\ddagger}(a)=0$ if $a\in \{ H, A_{\alpha},A_{\alpha}^{\dagger}\}^{'}_{\alpha}$. Now let us assume that there exists a steady state $\omega>0$,  we want to show that any $a\in\ker\mathcal{L}^{\ddagger}$ is also  contained in $\{ H, A_{\alpha},A_{\alpha}^{\dagger}\}^{'}_{\alpha}$. Because of Lemma \ref{lemma_starfix}, $a^{\dagger}a\in \ker\mathcal{L}^{\ddagger}$, which implies that
\begin{equation}
0=\mathcal{L}^{\ddagger}(a^{\dagger}a)-\mathcal{L}^{\ddagger}(a^{\dagger})a-a^{\dagger}\mathcal{L}^{\ddagger}(a)=\sum\limits_{\alpha}[a,A_{\alpha}]^{\dagger} [a,A_{\alpha}]
\end{equation}
and, since $[a,A_{\alpha}]^{\dagger} [a,A_{\alpha}]\ge 0$, the equality is attained if $[a,A_{\alpha}]=0$, $\forall \alpha$.  Clearly, also $a^{\dagger}\in \ker\mathcal{L}^{\ddagger}$, thus by the same argument one has $[a,A_{\alpha}^{\dagger}]=0$, $\forall \alpha$. Finally, from $\mathcal{L}^{\ddagger}(a)=\imath[H,a]=0$, we conclude that $a\in \{ H, A_{\alpha},A_{\alpha}^{\dagger}\}^{'}_{\alpha} $.

\end{proof}

In particular, this leads to (\cite{Frigerio1977, Frigerio1978, Spohn1980})

\begin{theorem}[\textbf{Frigerio}]
\label{th_frig1}
Let $\{\Lambda_t\}_{t\ge 0}$ be a CPTP semigroup with a faithful steady state. Then the following properties are equivalent:
\begin{enumerate}
    \item $\{ H, A_{\alpha},A_{\alpha}^{\dagger}\}^{'}_{\alpha}\simeq \mathbb{C}$;
    \item the steady state is unique.
\end{enumerate}
\end{theorem}
\begin{proof}
The proof follows from Theorem \ref{th_frig0} and the fact that $\dim\ker(\mathcal{L})=\dim\ker(\mathcal{L}^{\ddagger})$.
\end{proof}

We underline that this theorem provides a necessary and sufficient condition for relaxation towards a faithful steady state.
Nevertheless, while it is true that CPTP maps always possess at least one steady state, there is no a priori guarantee that such a state is full-rank, which makes it practically difficult to employ Theorem \ref{th_frig1} in several situations.

We also mention that a similar but weaker result is  (\cite{Evans1977, Baumgartner2008})
\begin{theorem}[\textbf{Evans}]
\label{th_evans}
Let $\{\Lambda^{\ddagger}_t\}_{t\ge 0}$ be a CP unital semigroup, then a projector $P: \mathscr{H}\rightarrow\mathscr{H}$ is conserved if and only if $P\in \{H,A_{\alpha},A_{\alpha}^{\dagger}\}_{\alpha}^{'}$.
\end{theorem}
\begin{proof}
If $P\in \{H,A_{\alpha},A_{\alpha}^{\dagger}\}_{\alpha}^{'}$ then it is easy to see that $\mathcal{L}^{\ddagger}(P)=0$. Now, let us assume the converse, i.e. $\mathcal{L}^{\ddagger}(P)=0$. From Kadison-Schwarz inequality we get that
\begin{equation}
0=\mathcal{L}^{\ddagger}(P)-\mathcal{L}^{\ddagger}(P)P-P\mathcal{L}^{\ddagger}(P)=\sum\limits_{\alpha}[P,A_{\alpha}]^{\dagger} [P,A_{\alpha}],
\end{equation}
which clearly implies that $[P,A_{\alpha}]=0$ and thus $[P,A_{\alpha}^{\dagger}]=0$, $\forall\alpha$. Finally, from $\mathcal{L}^{\ddagger}(P)=\imath[H,P]=0$ we conclude.
\end{proof}

As a corollary, if $\{ H, A_{\alpha},A_{\alpha}^{\dagger}\}_{\alpha}^{'}\simeq \mathbb{C}$ is the only condition that is satisfied, the theorem guarantees the absence of conserved projectors, namely the so-called Evans irreducibility for $\Lambda_t$. This is not enough, however, to assert that the kernel of $\mathcal{L}^{\ddagger}$ is one-dimensional, without the additional hypothesis in Theorem \ref{th_frig1}. This misconception, that we highlighted in the discussion following Theorem \ref{th_evansdaviescp}, was also a source of mistakes in some recent papers, as pointed out in Ref.  \cite{ZhangY2024}.

We now set out to prove some of the most important results in the theory of relaxation of quantum semigroups, as in particular the one derived separately by Spohn and Frigerio (\cite{Spohn1977, Frigerio1978}):

\begin{theorem}[\textbf{Spohn-Frigerio}]
\label{th_spohnfrig}
Let $\{\Lambda_t\}_{t\ge 0}$ be a CPTP semigroup and
let $\mathcal{J}=\{A_{\alpha}\}_{\alpha}$ be the set of jump operators. If 
\begin{equation}
\label{eq_condSF}
\begin{aligned}
\Span\{\mathcal{J}\} & \text{  is self-adjoint}, \\
\mathcal{J}^{'}& \simeq \mathbb{C},  \\
\end{aligned}
\end{equation}
then there exists a unique faithful steady state.
\end{theorem}

\begin{proof}

Let $\omega \ge 0$ be a generic fixed point of the semigroup, we want to show that this is full-rank (\cite{DiMeglio2026}). In order to do so, let us assume that there exists $|\psi\rangle\neq 0\in\ker(\omega)$, then from $\mathcal{L}(\omega)=0$ we obtain 
\begin{equation}
\langle\psi|\mathcal{L}(\omega)|\psi\rangle=\sum_{\alpha}\langle\psi|A_{\alpha}\omega A_{\alpha}^{\dagger}|\psi\rangle=0,
\end{equation}
which implies that $\sqrt{\omega}(A_{\alpha}^{\dagger}|\psi\rangle)=0$, $\forall\alpha $. Therefore, $A_{\alpha}^{\dagger}|\psi\rangle\in\ker(\omega)$, $\forall\alpha $, or equivalently $\Span\{A_{\alpha}^{\dagger}\}_{\alpha}(|\psi\rangle)\subseteq \ker(\omega)$. But, since by hypothesis the linear span of jumps is self-adjoint, then also $\Span\{A_{\alpha}\}_{\alpha }(|\psi\rangle)\subseteq \ker(\omega)$. By the same argument it is not difficult to see that 
\begin{equation}
\label{eq_keromegasp}
\Span\{ |\psi\rangle, A_{\alpha}|\psi\rangle, A_{\alpha}^{\dagger}|\psi\rangle, A_{\beta} A_{\alpha}|\psi\rangle, A_{\beta} A_{\alpha}^{\dagger}|\psi\rangle, ...\}_{\alpha,\beta,...}\subseteq \ker(\omega),
\end{equation}
so that the image of the algebra generated by the identity and the jump operators is inside the kernel, namely $\alg(\{1_H,A_{\alpha},A_{\alpha}^{\dagger}\}_{\alpha})(|\psi\rangle)\subseteq\ker(\omega)$. However, Theorem \ref{th_trivialalg}  guarantees that  $\alg(\{1_H,A_{\alpha},A_{\alpha}^{\dagger}\}_{\alpha})=\mathscr{B}$, due to the hypothesis of trivial commutant. But this means that $\ker(\omega)=\mathscr{H}$ and thus $\omega=0$, which is a contradiction.

Now, since $\{H,A_{\alpha},A_{\alpha}^{\dagger} \}_{\alpha}^{'} \subseteq \{A_{\alpha},A_{\alpha}^{\dagger}\}_{\alpha}^{'}=\{A_{\alpha}\}_{\alpha}^{'}\simeq \mathbb{C} $, Theorem \ref{th_frig1} guarantees that the full-rank steady state $\omega$ is unique.
\end{proof}

As an important note, Frigerio formulated the theorem in the infinite-dimensional case. In such a situation, one has to include the additional hypothesis of existence of a stationary state (not necessarily full-rank, a priori). 
Moreover, we stress out that the hypothesis of self-adjointness of the linear span generated by the jump operators does not mean that each jump operator must be self-adjoint, but rather that for each element $X\in \Span\{\mathcal{J}\}$, then $X^{\dagger}\in \Span\{\mathcal{J}\}$ as well. This property can be easily addressed by checking that, given $A_{\alpha}$, then its adjoint $A_{\alpha}^{\dagger}$ can be expressed via some linear combination of jumps. Different examples will be illustrated in Sections \ref{jordan_form_gkls} and \ref{ex_spohn}.

Finally, we underline that an alternative proof of the theorem can be found in Ref.  \cite{DiMeglio2026}.

Recently, another condition for relaxation towards a faithful steady state was found  by Yoshida, Zhang and Barthel (\cite{Yoshida2024, ZhangY2024}) utilizing distinct approaches.

We can utilize the general result proved by Yoshida in Ref. \cite{Yoshida2024}. 
\begin{proposition}
\label{prop_yoshida}
Let $\{\Lambda_t\}_{t\ge 0}$ be a CPTP semigroup such that any steady state is full-rank, then the semigroup is ergodic.
\end{proposition}
\begin{proof}
Let us assume that there exist linearly independent steady states $\rho_1$, $\rho_2$, which are both full-rank by hypothesis. We define $\sigma(x)=(1-x)\rho_1-x\rho_2$, with $x\in[0,1]$. Since the map $x\in[0,1]\rightarrow \sigma(x)\in\mathscr{B}$ is linear, the spectrum of $\sigma(x)$ is continuous in $x$ (see for instance Ref.  \cite{Horn1990}) and $\sigma(0)=\rho_1>0$, $\sigma(1)=-\rho_2<0$; therefore, there must be some $x_0\in(0,1)$ such that at least one eigenvalue is zero and the others are positive, namely $\sigma(x_0)\ge 0$. Now, because $\sigma(x_0)\in\ker\mathcal{L}$, $\sigma(x_0)$ has to be either positive definite or zero, so in this case $\sigma(x_0)=0$. But then, $0=\tr(\sigma(x_0))=1-2 x_0$, and thus $0=\sigma(\frac{1}{2})=\frac{1}{2}(\rho_1-\rho_2)$, which is a contradiction since $\rho_1\neq \rho_2$.
\end{proof}

We observe that the latter proposition allows one to directly prove Theorem \ref{th_spohnfrig}.

\begin{theorem}
\label{th_yoshzhang}
Let $\{ \Lambda_t\}_{t\ge 0}$ be a CPTP semigroup. If $\alg\Big(\Big\{1_H,H-\frac{\imath}{2}\sum\limits_{\alpha}A_{\alpha}^{\dagger} A_{\alpha}, A_{\alpha} \Big\}_{\alpha}\Big)=\mathscr{B}$, then there exists a unique faithful steady state.
\end{theorem}
\begin{proof}

First, we want to prove that, under the hypothesis of the theorem, any steady state is faithful, following the same argument in Theorem \ref{th_spohnfrig}. Let $\omega\ge 0$ be any fixed point, we assume that $\ker\omega$ is non-trivial. Let us consider $|\psi\rangle\in \ker\omega$, then
\begin{equation}
0=\langle\psi|\mathcal{L}(\omega)|\psi\rangle=\sum\limits_{\alpha}||\sqrt{\omega}A_{\alpha}^{\dagger}|\psi\rangle||^2,
\end{equation}
which implies that $\sqrt{\omega}A_{\alpha}^{\dagger}|\psi\rangle=0$, $\forall\alpha $, namely $A_{\alpha}^{\dagger}|\psi\rangle\in \ker\omega$. Now, let $K=H-\frac{\imath}{2}\sum\limits_{\alpha}A_{\alpha}^{\dagger} A_{\alpha}$, we consider
\begin{equation}
0=\mathcal{L}(\omega)|\psi\rangle=\imath\omega K^{\dagger}|\psi\rangle,
\end{equation}
which means that also $K^{\dagger}|\psi\rangle\in\ker\omega$. Iterating the argument as in Eq.\eqref{eq_keromegasp}, we obtain that 
$\alg(\{1_H, K^{\dagger}, A_{\alpha}^{\dagger} \}_{\alpha})(|\psi\rangle)\subseteq\ker(\omega)$. If $|\phi\rangle\in \ker(\omega)^{\perp}$, then for any $X\in\alg(\{1_H, K^{\dagger}, A_{\alpha}^{\dagger} \}_{\alpha}) $ we have
\begin{equation}
0=\langle \phi|X|\psi\rangle=\langle X^{\dagger}(\phi)|\psi\rangle,
\end{equation}
which in turn implies that $X^{\dagger}|\phi\rangle\in \ker(\omega)^{\perp}$. Thus, we obtain 
\begin{equation}
\alg(\{1_H, K, A_{\alpha} \}_{\alpha})(|\phi\rangle)\subseteq\ker(\omega)^{\perp}.
\end{equation}
But, since by hypothesis $\alg(\{1_H, K, A_{\alpha} \}_{\alpha})=\mathscr{B}$, then by Theorem \ref{th_burnside} the invariant subspace $\ker(\omega)^{\perp}$  is either trivial or the whole space, which is a contradiction. Finally, since any fixed point must be full-rank, Proposition \ref{prop_yoshida} implies the uniqueness.

\end{proof}

The theory discussed so far deals with relaxation towards full-rank steady states. In order to address situations where the unique fixed point is rank-deficient, the machinery developed around the concept of Davies irreducibility cannot be applied anymore. Nevertheless, this specific problem was studied with particular focus on the important case of pure steady states, given its relevance for state preparation and quantum computation.
We shall restrict ourselves to provide the main findings in Ref. \cite{Kraus}, whereas additional works can be found in Refs. \cite{Ticozzi2008, Ticozzi2010, Ticozzi2011, Schirmer2010, KogaYamamoto2012}.

The first result is represented by a criterion on the existence of pure steady states
\begin{theorem}[\textbf{existence of pure steady states}]
\label{th_exis_purest}
Let $\mathcal{L}$ be the GKLS generator in Eq.\eqref{markov_eq_compactform}, then $\mathcal{L}(|\Phi\rangle\langle\Phi|)=0$ if and only if
\begin{enumerate}
    \item $\Big(\imath H+\frac{1}{2}\sum\limits_{\alpha}A_{\alpha}^{\dagger}A_{\alpha}\Big)|\Phi\rangle=\lambda |\Phi\rangle$ for some $\lambda\in \mathbb{C}$;
    \item $A_{\alpha}|\Phi\rangle=\lambda_{\alpha}|\Phi\rangle$, for some $\lambda_{\alpha}\in \mathbb{C}$, $\forall \alpha$. Moreover, $2\Re(\lambda)=\sum\limits_{\alpha}|\lambda_{\alpha}|^2$.
\end{enumerate}
\end{theorem}

\begin{proof}
Let $T(\rho)=\sum\limits_{\alpha}A_{\alpha}\rho A_{\alpha}^{\dagger}$ and $Z=\imath H+\frac{1}{2}\sum\limits_{\alpha}A_{\alpha}^{\dagger}A_{\alpha}$, then $\mathcal{L}(|\Phi\rangle\langle\Phi|)=0$ is equivalent to 
\begin{equation}
\label{eq_purestatecond}
T(|\Phi\rangle\langle\Phi|)=Z|\Phi\rangle\langle\Phi|+|\Phi\rangle\langle\Phi|Z^{\dagger}.
\end{equation}
The "if" part follows immediately from the fact that Eq.\eqref{eq_purestatecond} is satisfied by the conditions above.
We want to prove the "only if" part. Since $T(|\Phi\rangle\langle\Phi|)\ge 0$, then $O=Z|\Phi\rangle\langle\Phi|+|\Phi\rangle\langle\Phi|Z^{\dagger}$ is a positive semidefinite operator. Now, we decompose $Z|\Phi\rangle=\lambda|\Phi\rangle+ |\Phi_{\perp}\rangle$, where $|\Phi_{\perp}\rangle \neq 0$ is orthogonal to $|\Phi\rangle$, hence the operator $O$ can be represented onto the space $\Span\{|\Phi\rangle,\frac{|\Phi_{\perp}\rangle}{||\phi_{\perp}||_H}\}$ as the $2\times 2$ matrix
\begin{equation}
O=\begin{pmatrix}
2\Re(\lambda) & ||\phi_{\perp}||_H\\
||\phi_{\perp}||_H & 0\\
\end{pmatrix},
\end{equation}
whose eigenvalues are $\Re(\lambda)\pm\sqrt{||\phi_{\perp}||_H^2+\Re(\lambda)^2}$, which is clearly a contradiction, since $O\ge 0$. Therefore, $|\Phi_{\perp}\rangle=0$ and $Z|\Phi\rangle=\lambda|\Phi\rangle$. This in turn implies that
\begin{equation}
\sum\limits_{\alpha}A_{\alpha}|\Phi\rangle\langle \Phi| A_{\alpha}^{\dagger}=2\Re(\lambda)|\Phi\rangle\langle \Phi|,
\end{equation}
from which it follows that $\sum\limits_{\alpha}|\langle \psi|A_{\alpha}|\Phi\rangle|^2=0$ for every $|\psi\rangle\perp |\Phi\rangle$, i.e. $\langle \psi|A_{\alpha}|\Phi\rangle=0$, $\forall\alpha$. But this means that $A_{\alpha}|\Phi\rangle=\lambda_{\alpha}|\Phi\rangle$, for some $\lambda_{\alpha}\in \mathbb{C}$ such that $2\Re(\lambda)=\sum\limits_{\alpha}|\lambda_{\alpha}|^2$.

\end{proof}

The following result provides a sufficient condition for relaxation towards a pure steady state. The key idea is that, even if impose that the space $D=\{|\psi\rangle\in \mathscr{H}| \mathcal{L}( |\psi\rangle\langle \psi|)=0\}$ is one dimensional via the conditions in Theorem \ref{th_exis_purest}, nothing prevents the existence of other mixed steady states with support onto $D^{\perp}$. Thus, we need to find some additional requirements that forbid such a situation.

\begin{theorem}[\textbf{uniqueness of a pure steady state}]
\label{th_uniq_purest}
Let $D=\Span\{|\Phi\rangle\}$ be the space of pure steady states. If there exists no non-trivial subspace $W\subseteq \Span\{|\Phi\rangle\}^{\perp}$ such that $A_{\alpha}(W)\subseteq W$, $\forall \alpha$, then $|\Phi\rangle\langle \Phi|$ is the unique fixed point.
\end{theorem}

\begin{proof}
Let $|\Phi\rangle\langle \Phi|$ be the unique element in the set of pure steady states.
Utilizing the fact that the generator is invariant under the gauge transformation
\begin{equation}
\begin{aligned}
A_{\alpha}&\rightarrow A_{\alpha}^{'}=A_{\alpha}+c_{\alpha}1_H,\\
H &\rightarrow H^{'}=H+\frac{1}{2\imath}\sum\limits_{\alpha}(c_{\alpha}^* A_{\alpha}-\text{h.c.}),
\end{aligned}
\end{equation}
we can shift the jump operators by $c_{\alpha}=-\lambda_{\alpha}$ in such a way that the conditions in Theorem \ref{th_exis_purest} now read
$A_{\alpha}|\Phi\rangle=0$ and $H|\Phi\rangle=E|\Phi\rangle$ for some $E\in \mathbb{R}$ (in other words, for a given pure steady state there always exists a representation of the generator in which it is a \emph{dark state}).

Now, let us assume that there exists another (mixed) steady state $\rho \ge 0$ with $\supp(\rho)\cap D^{\perp}\neq \emptyset$. We need the following steps:

\begin{enumerate}
\item The first thing that we want to prove is that the fixed point $\rho$ can be uniquely decomposed as $\rho=\rho_D+\rho_{D\perp}$, where $\supp(\rho_D)\subseteq D$ and $\supp(\rho_{D\perp})\subseteq D^{\perp}$. From $\mathcal{L}(\rho)=0$, we have $Z\rho+\rho Z^{\dagger}=T(\rho)\ge 0$ and $Z^{\dagger}|\Phi\rangle=-\imath H|\Phi\rangle=-\imath E|\Phi\rangle$, which implies that
\begin{equation}
\langle \Phi|Z\rho+\rho Z^{\dagger}|\Phi\rangle=0.
\end{equation}
But, since $O=Z\rho+\rho Z^{\dagger}\ge 0$, we also have that $O|\Phi\rangle=0$, i.e. $Z\rho|\Phi\rangle=\imath E\rho|\Phi\rangle$. Thus, 
\begin{equation}
\langle\Phi| \rho Z \rho|\Phi\rangle=\imath\langle\Phi| \rho H \rho|\Phi\rangle+\frac{1}{2}\langle\Phi| \rho \sum\limits_{\alpha}A_{\alpha}^{\dagger}A_{\alpha} \rho|\Phi\rangle=\imath  E\langle\Phi| \rho^2|\Phi\rangle.
\end{equation}
Since $\rho, H, \sum\limits_{\alpha}A_{\alpha}^{\dagger}A_{\alpha}  $ are all self-adjoint, the latter identity implies that
\begin{equation}
\begin{aligned}
A_{\alpha}\rho|\Phi\rangle= & 0, \\
H\rho|\Phi\rangle= & E\rho|\Phi\rangle,
\end{aligned}
\end{equation}
namely $\rho|\Phi\rangle\in D$. Hence, it follows the decomposition
$\rho=\rho_D+\rho_{D\perp}$, where $\rho_D=c |\Phi\rangle\langle \Phi|$, with $c\ge 0$ and $\rho_{D\perp}$ has support orthogonal to $D$.

\item The second thing we are going to show is that $A_{\alpha}(\supp(\rho))\subseteq \supp(\rho)$ for any steady state $\rho$. In order to show this, we utilize the fact that $\supp(\rho)=\ker(\rho)^{\perp}$. Let $|\psi\rangle\in \ker(\rho)$, then 
\begin{equation}
\langle\psi|T(\rho)|\psi\rangle=\sum\limits_{\alpha}||\sqrt{\rho}A_{\alpha}^{\dagger}|\psi\rangle||^2=\langle\psi|(Z\rho+\rho Z^{\dagger})|\psi\rangle=0, 
\end{equation}
hence $\sqrt{\rho}A_{\alpha}^{\dagger}|\psi\rangle=0$, i.e. $A_{\alpha}^{\dagger}|\psi\rangle\in \ker(\rho)$ for all $\alpha$ and for any $|\psi\rangle\in \ker(\rho)$. Now, if $|\chi\rangle\in \supp(\rho)$, then by orthogonality $\langle \chi |A_{\alpha}^{\dagger}|\psi\rangle=0$, i.e. $A_{\alpha}|\chi\rangle\perp \ker(\rho)$, $\forall\alpha$, which in turns implies that 
 $A_{\alpha}(\supp(\rho))\subseteq \supp(\rho)$.
\end{enumerate}
Now, from the decomposition $\rho=c|\Phi\rangle\langle\Phi|+\rho_{D\perp}$, we clearly obtain that $\mathcal{L}(\rho_{D\perp})=0$, for $\rho_{D\perp}\ge 0$. Therefore, $A_{\alpha}(\supp(\rho_{D\perp}))\subseteq \supp(\rho_{D\perp})$, which is a contradiction, since by hypothesis there cannot be any non-trivial subspace inside $D^{\perp}$ which is invariant under the action of all jump operators. Hence, it must be $\rho_{D\perp}=0$, which implies the thesis.

\end{proof}

\section{\label{sec_examples}Examples}

In this section, we provide several examples that allow us to illustrate in detail the theory so far exposed. For concreteness, the Hilbert space of a $N$-dimensional system is denoted with $\mathbb{C}^N$, whereas the corresponding space of operators, which is isomorphic to the space of $N\times N$ complex matrices, will simply be $M_N(\mathbb{C})$, with $1_N$ the identity matrix. Moreover, we will use the convenient notation $\mathcal{D}[L](\cdot)\coloneqq L \cdot L^{\dagger}-\frac{1}{2}\{L^{\dagger}L,\cdot\}$.

\subsection{\label{ex_spPmaps}Spectrum of positive maps}

We will begin with some examples of spectra of positive maps describing relevant physical processes  (\cite{nielsen2010}).
In the following, $\Lambda$ is a CPTP map acting onto the qubit space $M_2(\mathbb{C})$.

\begin{enumerate}
\item \emph{Pure dephasing}. A typical example of quantum channel is that describing the dephasing of a two-level system in the basis $|0\rangle, |1\rangle$, as given by 
\begin{equation}
\Lambda(X)=\frac{1+\eta}{2}X+\frac{1-\eta}{2}\sigma_zX\sigma_z,
\end{equation}
where $\sigma_z=|1\rangle\langle 1|-|0\rangle\langle 0|$ and $-1<\eta<1$. The spectrum is $\Sp(\Lambda)=\{1,\eta\}$, with both eigenvalues double degenerate. The set of fixed points is 
$F_{\Lambda}=\Span\{|0\rangle\langle 0|, |1\rangle\langle 1|\}$.

\item \emph{Amplitude damping}. Another interestingly physical process is provided by the channel $\Lambda(X)=\sum\limits_{\alpha=0,1}K_{\alpha}X K_{\alpha}^{\dagger}$ with Kraus operators
\begin{equation}
\begin{aligned}
K_0=& |0\rangle\langle 0|+\sqrt{1-\gamma}|1\rangle\langle 1|,\\
K_1=& \sqrt{\gamma}|0\rangle\langle 1|,
\end{aligned}
\end{equation}
with $0<\gamma<1$. This channel describes an energy relaxation process.
The eigenvalues are $\Sp(\Lambda)=\{1, 1-\gamma,\sqrt{1-\gamma}, \sqrt{1-\gamma}\}$, and the unique stationary state is the ground state $|0\rangle\langle 0|$. This channel is mixing, in the sense that $\lim\limits_{n\rightarrow\infty}\Lambda^n(\rho)=|0\rangle\langle 0|$, for any state $\rho$.

\item \emph{Depolarizing noise}. We finally consider 
\begin{equation}
\Lambda(X)=\frac{1}{3}X+\frac{1}{3}\sigma_x X \sigma_x +\frac{1}{3}\sigma_z X \sigma_z,
\end{equation}
which represents a process describing both dephasing and bit flip of a qubit with equal probability $p=\frac{1}{3}$.
The spectrum can be easily computed and reads $\Sp(\Lambda)=\{1, \pm\frac{1}{3}\}$, with $\deg(\frac{1}{3})=2$. The unique fixed point is the maximally mixed state.
Dephasing and depolarizing channels are simple instances of completely positive maps with negative eigenvalues.

\end{enumerate}

\subsection{\label{jordan_form_gkls}Spectral decomposition of GKLS generators for a qubit system}

We now move to analyze some relevant examples concerning the spectrum of quantum dynamical semigroups, focusing our attention on a single qubit. 
We start from a paradigmatic model of Markovian dissipation, as the one described by the GKLS generator
\begin{equation}
\mathcal{L}(\rho)=-\imath\Big[\frac{\omega}{2}\sigma_z,\rho\Big]+\gamma_+\mathcal{D}[\sigma_+](\rho)+\gamma_-\mathcal{D}[\sigma_-](\rho), 
\end{equation}
with $\gamma_{\pm}>0$. This generator, which models amplitude damping and pumping in the Hamiltonian eigenbasis, represents a good description of the dissipative dynamics occurring between two energy levels of an atom weakly coupled to an infinitely large thermal bath, as for instance electromagnetic radiation inside a cavity (\cite{Breuer2007}). From
\begin{equation}
\begin{aligned}
\mathcal{L}(1_2)=& (\gamma_+-\gamma_-)\sigma_z,\\
\mathcal{L}(\sigma_z)=& -(\gamma_+ + \gamma_-)\sigma_z \\
\mathcal{L}(\sigma_{\pm})=& \mp\imath\omega\sigma_{\pm}-\frac{1}{2}(\gamma_+ + \gamma_-)\sigma_{\pm}, \\
\end{aligned}
\end{equation}
we can determine the matrix representation $[\mathcal{L}]_{ij}=(X_i,\mathcal{L}(X_j))_{\text{HS}}$ of the generator, where $X_i,X_j$ belong to the basis $X_i\in \Big\{\frac{1_2}{\sqrt{2}}, \frac{\sigma_z}{\sqrt{2}}, \sigma_{\pm}\Big\}$, namely
\begin{equation}
[\mathcal{L}]=\begin{pmatrix}
0 & 0 & 0 & 0 \\
\gamma_+-\gamma_- & -(\gamma_+ +\gamma_-) & 0 & 0 \\
0 & 0 &-\frac{1}{2}(\gamma_+ + \gamma_-) -\imath\omega & 0\\
0 & 0 &  0 & -\frac{1}{2}(\gamma_+ + \gamma_-) +\imath\omega 
\end{pmatrix}.
\end{equation}
Therefore, the spectrum reads
\begin{equation}
\label{eq_spectr_qubit}
\Sp(\mathcal{L})=\Big\{0,  -(\gamma_+ +\gamma_-) ,-\frac{1}{2}(\gamma_+ + \gamma_-) \pm\imath\omega \Big\},
\end{equation}
where the unique fixed point is
\begin{equation}
\rho_{\text{ss}}=
\frac{\gamma_+}{\gamma_++\gamma_-}|1\rangle\langle 1|+ \frac{\gamma_-}{\gamma_++\gamma_-}|0\rangle\langle 0|.
\end{equation}
We underline that when the \emph{detailed balance condition} $\gamma_+=e^{-\beta\omega}\gamma_-$ is satisfied, the fixed point is precisely given by the Gibbs state $\rho_{\text{ss}}=\frac{e^{-\beta H_S}}{\tr e^{-\beta H_S}} $ (\cite{Breuer2007}).

From Eq.\eqref{eq_spectr_qubit}, one can clearly see that the  semigroup is ergodic and relaxing, as expected from Theorem \ref{th_nolimitcycl}.
We observe that the relaxation property can be directly addressed applying Spohn-Frigerio theorem (Theorem \ref{th_spohnfrig}). In fact, the linear span obtained from the set of jump operators (incorporating the dissipation rates) $\mathcal{J}=\{\sqrt{\gamma_+}\sigma_+,\sqrt{\gamma_-}\sigma_-\}$ is closed under adjoint operations, while it is not difficult to show that the only operators that commute with all jumps are those proportional to the identity.

We consider now a different type of dissipative dynamics, as given by
\begin{equation}
\mathcal{L}(\rho)=-\imath\Big[\frac{\omega}{2}\sigma_z,\rho\Big]+\gamma_x\mathcal{D}[\sigma_x](\rho)+\gamma_y\mathcal{D}[\sigma_y](\rho),
\end{equation}
with $\gamma_x,\gamma_y>0$. This generator can model, for instance, situations where a spin-$1/2$ particle in a magnetic field is subject to a relaxation process along the $x$ and $y$ axes (\cite{Abo2024}).

The generator acting onto the basis $\Big\{1_2,\sigma_x,\sigma_y,\sigma_z\Big\}$ gives
\begin{equation}
\begin{aligned}
\mathcal{L}(1_2)=& 0,\\
\mathcal{L}(\sigma_z)=& -\Big(2\gamma_x+2\gamma_y \Big)\sigma_z, \\
\mathcal{L}(\sigma_x)=& -2\gamma_y\sigma_x+\omega\sigma_y,\\
\mathcal{L}(\sigma_y)=&  -2\gamma_x\sigma_y-\omega\sigma_x.\\
\end{aligned}
\end{equation}
From the action of $\mathcal{L}$ onto the subspace $\Span\{1_2,\sigma_z\}$ we already have the eigenvalues $\lambda_0=0$, $\lambda_z=-2(\gamma_x+\gamma_y)$, whereas the remaining part of the spectrum is determined by the analysis of the generator restricted to the subspace $\mathscr{C}=\Span\{\sigma_x,\sigma_y\}$, namely
\begin{equation}
M\coloneqq [\mathcal{L}|_{\mathscr{C}}] =\begin{pmatrix}
  -2\gamma_y & -\omega  \\
 \omega &  - 2\gamma_x \\
\end{pmatrix}.
\end{equation}
This matrix has eigenvalues $\lambda_{\pm}=-(\gamma_x+\gamma_y)\pm \sqrt{(\gamma_x-\gamma_y)^2-\omega^2}$, and the corresponding (not normalized) eigenoperators for the generator read
\begin{equation}
\eta_{\pm}=\Big(\zeta\pm \sqrt{\zeta^2-1}\Big)\sigma_x+\sigma_y,
\end{equation}
where we introduced $\zeta=\frac{\gamma_x-\gamma_y}{\omega}$. One can easily check that these eigenoperators are not orthogonal with respect to the Hilbert-Schmidt product, which is a clear sign of the fact that $\mathcal{L}$ is generally not a normal operator. Depending on the value of $\zeta$, we can determine three different regimes:
\begin{enumerate}
    \item $|\zeta|<1$. The eigenvalues are complex conjugate (with non-zero imaginary part). $\eta_{\pm}$ are linearly independent operators, hence since the generator possesses 4 distinct eigenvalues with 4 corresponding eigenoperators, $[\mathcal{L}]$ can be diagonalized via an invertible transformation (generally not unitary);
    \item $|\zeta|>1$. The spectrum is purely real, and it is not difficult to see that $\lambda_{\pm}<0$ for any value of $\gamma_x,\gamma_y,\omega$. Similar considerations that in the previous case hold here as well;
    \item $|\zeta|=1$. This case is of particular interest.
    For $\zeta=\pm 1$, $\lambda_{\pm}$ collapse into a single eigenvalue $\tilde{\lambda}=-(\gamma_x+\gamma_y)$, with algebraic multiplicity $m_a(\tilde{\lambda})=2$. Similarly, also the corresponding eigenoperators become the same, a phenomenon called \emph{coalescence} (\cite{Minganti2019}). Specifically, it is not difficult to see that  for $\zeta=\pm 1$ the matrix $M$ is defective, i.e. it  does not admit enough linearly independent eigenvectors (the geometric multiplicity of the eigenvalue is $m_g(\tilde{\lambda})=1$). In such a situation, one can still make use of the Jordan canonical form, that is to say $M$ is similar to the Jordan block
    \begin{equation}
    J=\begin{pmatrix}
    \tilde{\lambda} & 1 \\
    0 & \tilde{\lambda} \\
    \end{pmatrix},
    \end{equation}
    which in turn implies that
    \begin{equation}
    [\mathcal{L}]=S \Big(\lambda_0  \oplus \lambda_z  \oplus J \Big)S^{-1},
    \end{equation}
    for some invertible matrix $S$.
    
    The points in the parameter space generated by $\gamma_x,\gamma_y,\omega$ which break down diagonalizability are called the \emph{exceptional points} of the generator, and represent singularities in the spectrum that leave measurable signatures in the dynamics.
    For instance, if we assume $\gamma_x=2\omega,\gamma_y=\omega\neq 0$, an initial state with non-zero coherence in the Hamiltonian eigenbasis exhibits polynomial corrections to the exponential decay towards the steady state, as
    \begin{equation}
    \rho=\begin{pmatrix}
    1/2 & C \\
    C^* & 1/2 \\ 
    \end{pmatrix} \rightarrow e^{t\mathcal{L}}(\rho)=\begin{pmatrix}
    1/2 &  e^{-3\omega t}\Big( (1+\imath\omega t)C+\omega t C^* \Big) \\
    \text{c.c.} & 1/2 \\
    \end{pmatrix}.
    \end{equation}
    Exceptional points and eigenvector coalescence are object of extensive investigation in the literature concerning non-Hermitian physics (for the essential references, see Refs. \cite{Bender1998, Heiss2012,Ashida2020, Minganti2019, Minganti2020, Sun2024}).
\end{enumerate}

In spite of the diverse behavior of the transient dynamics, for $t\rightarrow\infty$ the qubit relaxes to the maximally mixed state
when both dissipative rates are nonzero, or when exactly one rate is nonzero and $\omega\neq 0$.
Once again, the relaxation  property can be easily addressed by means of Spohn-Frigerio theorem. We observe that, however, if we set $\gamma_y=0$ ($\omega\neq 0$) the dynamics is still relaxing towards the identity, but Theorem \ref{th_spohnfrig} does not apply anymore. In fact, if the set of jump operators reduces to $\mathcal{J}=\{\sqrt{\gamma_x}\sigma_x\}$ its linear span is still self-adjoint, but the irreducibility hypothesis ceases to be valid. 

In this situation, one can still invoke Frigerio's first theorem (Theorem \ref{th_frig1}). In particular, the semigroup generated by $\mathcal{L}(\cdot)=-\imath\Big[\frac{\omega}{2}\sigma_z,\cdot\Big]+\gamma_x\mathcal{D}[\sigma_x](\cdot)$
includes the identity as a full-rank fixed point, hence its uniqueness is guaranteed by the fact that $\{\sigma_z,\sigma_x\}$ has indeed a trivial commutant set. 

\subsection{\label{ex_daviesevans}Davies vs Evans reducible maps}

In this section, we shall discuss the notions of Davies and Evans reducible positive maps introduced in Section \ref{sec_irremaps}.

An interesting case of study to illustrate the concepts of reducibility is inspired by the \emph{leakage} problem in quantum computation (\cite{KnillLaflammeZurek1998,ByrdWuLidar2004,AliferisTerhal2007}). Ideal qubits utilized in a quantum computer are two-level systems, however physical systems clearly have access to additional energy levels. Imperfections in the logical operations applied to the qubits or unwanted couplings with the surrounding environment  might lead to a leakage from the two-level subspace towards other energy levels. 

We consider a simple toy model of leaked dynamics in a three-level system. The phenomenon is described by the CPTP map $\Lambda: M_3(\mathbb{C})\rightarrow M_3(\mathbb{C})$ with Kraus set
\begin{equation}
\begin{aligned}
K_1=& \sqrt{p}|2\rangle\langle 1|, \\
K_2=& |0\rangle\langle 0|+\sqrt{1-p}e^{-\imath\theta_1}|1\rangle\langle 1|+e^{-\imath\theta_2}|2\rangle\langle 2|,
\end{aligned}
\end{equation}
where $|0\rangle, |1\rangle$ represent the computational basis for the ideal qubit and $|2\rangle$ is some higher energy level. The Kraus operator $K_1$ provides the population transfer from $|1\rangle$ to $|2\rangle$ occurring with probability $p\in (0,1)$. For $p=0$, the noisy channel reduces to a purely unitary dynamics described by the coherent evolution operator $U=|0\rangle\langle 0|+e^{-\imath\theta_1}|1\rangle\langle 1|+e^{-\imath\theta_2}|2\rangle\langle 2|$.

First, we can analyze the limit set.
The spectrum is given by 
\begin{equation}
\Sp(\Lambda)=\{ 1, 1,1-p, \sqrt{1-p}e^{\pm\imath\theta_1}, e^{\pm\imath\theta_2}, \sqrt{1-p}e^{\pm\imath(\theta_2-\theta_1)}\},
\end{equation} 
whereas for $p\neq 0,1$ and $e^{\imath\theta_2}\neq 1$ the sets of fixed points and nonstationary peripheral modes are
\begin{equation}
\begin{aligned}
F_{\Lambda}=&\Span\{ |0\rangle\langle 0|, |2\rangle\langle 2|\}, \\
\chi_{\Lambda}=&\{ |0\rangle\langle 2|, |2\rangle\langle 0| \}.
\end{aligned}
\end{equation}
It is not difficult to check the characterization provided by Theorem \ref{th_burgarth} for such a set of nonstationary peripheral modes. For instance, $X=|0\rangle\langle 2|$ can be expressed as $X=V|X|$ where $V=|0\rangle\langle 2|+|2\rangle\langle 0|+|1\rangle\langle 1|$ is unitary and $|X|=|2\rangle\langle 2|$, the latter being precisely a fixed point. Since the chosen steady states are rank-one, they coincide with the projectors $P_n=|n\rangle\langle n|$ for $n=0,2$ onto the support, which trivially Davies-reduce $\Lambda$, in agreement with Proposition \ref{prop_invsub}. 
A quick analysis of the adjoint CP unital map $\Lambda^{\ddagger}$ shows that $F_{\Lambda^{\ddagger}}=\Span\{|0\rangle\langle 0|, |1\rangle\langle 1|+|2\rangle\langle 2|\}$, hence the conserved projectors
$P_0=|0\rangle\langle 0|$, $Q=|1\rangle\langle 1|+|2\rangle\langle 2|$ Evans-reduce the channel $\Lambda$. According to Theorem \ref{th_evansdaviescp}, these projectors must also Davies-reduce $\Lambda$, i.e. they generate invariant subspaces. For $P_0$ this property was already checked, whereas one we can verify that for the subspace
$Q\mathscr{B}Q=\Span\{|1\rangle\langle 1|, |1\rangle\langle 2|, |2\rangle\langle 1|, |2\rangle\langle 2| \}$ we have $\Lambda(Q\mathscr{B}Q)\subseteq Q\mathscr{B}Q$.
On the other hand, we remark that $P_2=|2\rangle\langle 2|$ Davies-reduces but does not Evans-reduce the channel.
Following the results in Proposition \ref{prop_cpdaviesred} and Theorem \ref{th_evansdaviescp}, for $P=P_0,Q$, we have 
$P K_n P_{\perp}=P_{\perp} K_n P$, $\forall n$, whereas for $P=P_2$ we have $P_{2,\perp} K_n P_2=0$, $\forall n$, but $P_2 K_n P_{2,\perp}\neq 0$ for at least one $n$; in particular, $P_2 K_1 P_{2,\perp}=K_1$ and $P_2 K_2 P_{2,\perp}=0$.

The physical implication of Davies reducibility is that the projector $P\in \{P_0,P_2, Q\}$ generates an invariant subspace, i.e. any initial state with support onto $P(\mathscr{H})$, where $\mathscr{H}=\mathbb{C}^3$, will be confined to stay inside the subspace $P\mathscr{B}P$. Evans reducibility is, however, a stronger condition, in that implies that the evolution can neither enter nor escape the subspace $P\mathscr{B}P$. In particular, we observe that any initial state $\rho\in Q\mathscr{B}Q$ cannot escape such a subspace and populate the $|0\rangle\langle 0|$ ground state, whereas it can enter the attractive subspace $|2\rangle\langle 2|$, which is in fact a \emph{basin of attraction} within the subspace $\Span\{|1\rangle, |2\rangle\}=Q(\mathscr{H})$.

Moreover, we observe that the decomposition induced by $P_2$ onto the operator space includes further constraints that those highlighted in the right panel of Fig.\ref{fig_davies_scheme}. In particular, because of the structure of the Kraus operators, $K_1=P_2 K_1 P_{2,\perp}$ and $K_2=P_2 K_2 P_2+P_{2,\perp} K_2 P_{2,\perp}$, one can easily check that the "pathways" 
\begin{equation}
\begin{aligned}
P_{2,\perp}\mathscr{B}P_2, P_{2}\mathscr{B}P_{2,\perp}&\rightarrow P_{2}\mathscr{B}P_2,\\
P_{2,\perp}\mathscr{B}P_{2,\perp}&\rightarrow P_{2,\perp}\mathscr{B}P_2, P_{2}\mathscr{B}P_{2,\perp},\\
\end{aligned}
\end{equation}
are forbidden for this leakage channel.

Finally, it is interesting to comment on the case of a continuous evolution, rather than a discrete channel.
If we replace $p\rightarrow p(t)=1-e^{-\gamma t}$, $\theta_i\rightarrow \theta_i(t)=\Delta_i t$, with $\gamma>0$, then the channel becomes a dynamical map $\{\Lambda_t\}_{t\ge 0}$ which satisfies a GKLS master equation with generator
\begin{equation}
\mathcal{L}(\rho)=-\imath[H,\rho]+A\rho A^{\dagger}-\frac{1}{2}\{A^{\dagger}A,\rho\},
\end{equation}
where $H=\Delta_1|1\rangle\langle 1|+\Delta_2|2\rangle\langle 2|$ and $A=\sqrt{\gamma}|2\rangle\langle 1|$. In this case, Theorem \ref{th_evans} establishes the equivalence between the set of conserved projectors and the commutant of the set $\{H,A,A^{\dagger}\}$. Specifically, one can exactly verify that $\{H,A,A^{\dagger}\}^{'}=\Span\{ P_0,Q \} $.

\subsection{\label{ex_ptp}An ergodic PTP semigroup which is not relaxing}

The fundamental result derived in Theorem \ref{th_nolimitcycl} guarantees the equivalence between ergodicity and relaxation for  CPTP semigroups. This property is not true, however, when the evolution is positive but not completely positive, as we are going to illustrate with the following example.

Let us consider a qubit system which evolves according to the semigroup $\{\Lambda_{t}=e^{t\mathcal{L}}\}_{t\ge 0}$, where
\begin{equation}
\mathcal{L}(\rho)=-\imath\Big[\frac{\omega}{2}\sigma_z,\rho\Big]+\sum\limits_{j=x,y,z}\Gamma_j\mathcal{D}[\sigma_j](\rho),
\end{equation}
$\Gamma_x=\frac{\gamma}{2}$, $\Gamma_y=\frac{\gamma}{2}$, and $\Gamma_z=-\frac{\gamma}{2}$, with $\gamma>0$ and $\omega\neq 0$. The generator has a GKLS-like form, but with a negative dissipation rate. 

The master equation can be integrated analytically for an arbitrary initial state $\rho(0)$, which gives
\begin{equation}
\rho(t)=\Lambda_t(\rho(0))=\begin{pmatrix}
\frac{1}{2}+\Big(\rho_{00}(0)-\frac{1}{2}\Big)e^{-2\gamma t} & \rho_{01}(0)e^{\imath\omega t} \\
\rho_{10}(0)e^{-\imath\omega t} & \frac{1}{2}+\Big(\rho_{11}(0)-\frac{1}{2}\Big)e^{-2\gamma t}  \\
\end{pmatrix}.
\end{equation}
In particular, one can easily check that $\rho(t)$ is positive at any time, for every initial density matrix $\rho(0)$. 
On the other hand, the (normalized) Choi matrix expressed in the ordered basis $\{|00\rangle,|01\rangle, |10\rangle,|11\rangle\}$ reads
\begin{equation}
C_t=(\Lambda_t\otimes 1_4)(|\Omega\rangle\langle\Omega|)=\frac{1}{4}\begin{pmatrix}
1+e^{-2\gamma t} & 0 & 0 & 2 e^{\imath\omega t} \\
0 &1-e^{-2\gamma t}  & 0 & 0 \\
0 & 0 &1-e^{-2\gamma t}   & 0 \\
2 e^{-\imath\omega t} & 0 & 0 &  1+e^{-2\gamma t}\\
\end{pmatrix},
\end{equation}
with one eigenvalue given by $\frac{e^{-2\gamma t}-1}{4}<0$, $\forall t>0$, which shows that the evolution cannot be CP.

Finally, the spectrum of the generator is given by
\begin{equation}
\Sp(\mathcal{L})=\{0, -2\gamma, \pm \imath\omega\},
\end{equation}
hence the semigroup is ergodic, with the maximally mixed state as the unique fixed point, but it is clearly not relaxing, due to presence of purely imaginary eigenvalues.

\subsection{\label{ex_spohn}Relaxing dynamics for many-body systems}

In the previous examples, we generally focused our attention to low-dimensional systems. In the following, we will discuss the application of the main relaxation Theorems \ref{th_spohnfrig}, \ref{th_yoshzhang} to a many-body system. 

We consider $N$ spin-1/2 systems described by the Hilbert space $\mathscr{H}=\bigotimes\limits_{j=1}^N \mathbb{C}^2$. As a standard example, we will consider a 1D Ising model with open boundary conditions, with Hamiltonian 
\begin{equation}
H=-J\sum\limits_{j=1}^{N-1}\sigma_x^{(j)}\sigma_x^{(j+1)}-h\sum\limits_{j=1}^N \sigma_z^{(j)},
\end{equation}
where $J,h>0$. Additionally, the system is subject to a Markovian dissipation described by a GKLS master equation, with set of jump operators
\begin{equation}
\mathcal{J}=\Big\{\sqrt{\gamma_+^{(j)}}\sigma_+^{(j)}, \sqrt{\gamma_-^{(j)}}\sigma_-^{(j)}\Big\}_{j=1,...,N},
\end{equation}
where $\gamma_+^{(j)}\ge 0$, $\gamma_-^{(j)}\ge 0$. 
For $\gamma_+^{(j)}\neq 0$, $\gamma_-^{(j)}\neq 0$, $\forall j=1,...,N$, the linear span $\Span(\mathcal{J})$ is clearly self-adjoint, hence the first condition required by Theorem \ref{th_spohnfrig} applies. We want to address now the second condition, namely $\mathcal{J}^{'}\simeq \mathbb{C}$. Rather than studying the commutant set, a much simpler strategy is to leverage the result provided by Theorem \ref{th_trivialalg} in order to show that the algebra generated by $\mathcal{J}$ is the entire operator space $\mathscr{B}(\mathscr{H})$. The advantage of this approach is that one can conveniently make use of linear combinations, multiplications, and consequently typical algebraic structures (such as commutators and anticommutators).

Now, given the Hilbert space $\mathscr{H}=\bigotimes\limits_{j=1}^N \mathscr{H}_j$, the corresponding operator space is isomorphic to the tensor product $\mathscr{B}(\mathscr{H})\cong\bigotimes\limits_{j=1}^N \mathscr{B}(\mathscr{H}_j)$, where $\mathscr{B}(\mathscr{H}_j)\cong M_2(\mathbb{C})$ for our spin-1/2 system. Clearly, each subalgebra $\alg(\{\sigma_+^{(j)},\sigma_-^{(j)} \})$ generates a local space of operators, as in particular
$\alg(\{\sigma_+^{(j)},\sigma_-^{(j)} \})=\{X_j\in \mathscr{B}(\mathscr{H})| X_j=1_2\otimes...\otimes X\otimes ...1_2 \text{ s.t. } X\in M_2(\mathbb{C})\}$. Therefore, it easily follows that 
$\alg(\mathcal{J})=\alg(\{\sigma_+^{(j)},\sigma_-^{(j)} \}_{j=1,...,N})=\bigotimes\limits_{j=1}^N \mathscr{B}(\mathscr{H}_j)$.
Hence, both conditions of Theorem \ref{th_spohnfrig} apply, and the system is guaranteed to relax towards a full-rank steady state.

We consider now the case where all dissipation rates are zero, but the contributions acting on the first site, i.e. $\mathcal{J}=\{\sqrt{\gamma_+}\sigma_+^{(1)}, \sqrt{\gamma_-}\sigma_-^{(1)}\}$
where $\gamma_+ > 0$, $\gamma_- > 0$ (\cite{ZhangY2024}). This represents a simple instance of a \emph{boundary-driven dissipative system},  i.e. 1D quantum systems coupled to different baths at the edges, which provide a rich framework to study transport phenomena in nonequilibrium steady states (for essential references, see Refs. \cite{Prosen2008, Prosen2015, Landi2022}).

In this case, although the set of jump operators is still self-adjoint, the commutant is not trivial anymore since every operator with support onto $\mathscr{H}_j$ for $j=2,...,N$ commutes with the jumps. 
Nevertheless, Theorem \ref{th_yoshzhang} offers a valid alternative.  The key idea is that, while the dissipation acts locally, the Hamiltonian contains interaction terms that connect different subspaces, potentially allowing the set $\{1_N, K, A_1, A_2\}$, where 
\begin{equation}
\begin{aligned}
K=&  H-\frac{\imath}{2}\sum\limits_{\alpha=1,2}A_{\alpha}^{\dagger}A_{\alpha},\\
A_1=&\sqrt{\gamma_+}\sigma_+^{(1)}, \\A_2=&\sqrt{\gamma_-}\sigma_-^{(1)},
\end{aligned}
\end{equation}
in Theorem \ref{th_yoshzhang} to generate the full operator space. Let 
$\mathscr{A}=\alg(\{1_N, K, A_1, A_2\}) $ and $\mathscr{\tilde{B}}_j=\{X_j\in \mathscr{B}(\mathscr{H})| X_j=1_2\otimes...\otimes X\otimes ...1_2 \text{ s.t. } X\in M_2(\mathbb{C})\}$, then we need to prove that $\mathscr{\tilde{B}}_j\subset \mathscr{A}$ for all $j$.
Clearly, $\mathscr{\tilde{B}}_1=\alg(\{\sigma_+^{(1)},\sigma_-^{(1)}\})\subset \mathscr{A}$. We also have that
\begin{equation}
\begin{aligned}
[K,\sigma_y^{(1)}]& =-2\imath J\sigma_z^{(1)}\sigma_x^{(2)}+2\imath h\sigma_x^{(1)}+\frac{\gamma_+-\gamma_-}{2}\sigma_x^{(1)}\in \mathscr{A}\Rightarrow\sigma_x^{(2)}\in \mathscr{A}, \\
\Rightarrow[K,\sigma_x^{(2)}]&=-2\imath h \sigma_y^{(2)} \in \mathscr{A}, \\
\Rightarrow[\sigma_x^{(2)},\sigma_y^{(2)}]&=2\imath\sigma_z^{(2)} \in \mathscr{A},
\end{aligned}
\end{equation}
hence $\mathscr{\tilde{B}}_2=\alg(\{\sigma_x^{(2)},\sigma_y^{(2)},\sigma_z^{(2)}\})\subset \mathscr{A}$. Therefore, extending the argument by induction over $j$ one can easily show that $\mathscr{\tilde{B}}_j\subset\mathscr{A}$, $\forall j=1,...,N$, thus the boundary-driven chain is also relaxing towards a full-rank steady state.
Additionally, we observe that $\mathscr{A}$ is a unital and self-adjoint algebra for $\gamma_{\pm}\neq 0$, hence the Von Neumann bicommutant theorem mentioned in Section \ref{sec_irralg} (see discussion following Theorem \ref{th_trivialalg}) implies that $\mathscr{A}^{'}$ is trivial.

Similar instances of many-body systems with relaxing dynamics are analyzed in Ref. \cite{ZhangY2024}.

\section{Final remarks}

In this tutorial, we have introduced the fundamental concepts underlying the relaxation theory of quantum dynamical semigroups  on finite-dimensional spaces.

Some key aspects that the reader should keep in mind are summarized in the following points.

\begin{enumerate}
    \item Positive maps have eigenvalues inside a complex disk. For positive TP or unital maps, the disk has unit radius and at least one fixed point is always guaranteed to exist. For quantum dynamical semigroups, the GKLS generator has corresponding spectrum contained inside the complex left-half plane. In general, neither positive maps nor the generators can be diagonalized via unitary operators, whereas the Jordan decomposition always  applies.
    
    \item The long-time dynamics is fully determined by the eigenvalues lying on the boundary of the spectrum. For a quantum dynamical semigroup, this set consists of elements in the kernel of the generator (steady states) and purely imaginary eigenvalues (nonstationary peripheral modes).

    \item In the case of evolution given by a quantum dynamical semigroup, the uniqueness of a steady state (ergodicity) automatically enforces the absence of nonstationary peripheral modes. Therefore, the relaxation property amounts to finding conditions such that the kernel of the GKLS generator is simple (namely, one dimensional).
    
    \item Ergodic channels with a full-rank steady state can be further characterized in terms of the absence of invariant subspaces generated by projectors onto the underlying Hilbert space, as dictated by the notion of Davies irreducibility. In turn, in case of a quantum dynamical semigroup, the latter notion can be linked to the analysis
    of suitable algebras of operators constructed from the Hamiltonian and the set of jump operators. 
    
\end{enumerate}

We stress that, while the majority of the aforementioned topics has been treated extensively, some others have only been briefly touched in this tutorial. For instance, in contrast to the conditions for ergodicity, it is of general interest to study and characterize the presence of multiple steady states and their relation to symmetries of the generator, as concisely mentioned in Section \ref{sec_irremaps} (the interested reader can find more details in Refs. \cite{Baumgartner2007, Baumgartner2008, Albert2014, Albert2019, Minganti2018}). Similarly, the analysis of relaxation conditions towards rank-defective states was only shorty discussed at the end of Section \ref{sec_relgkls}.

On the other hand, additional issues that were not covered here, but are nevertheless linked to the phenomenology of relaxation, include the analysis of the speed of convergence towards the steady state
(for an essential literature, see Refs. \cite{Temme2010, Temme2013,KastoryanoTemme2013, Szehr2015, Znidaric2015}), and conditions for thermalization (see for instance Refs. \cite{Davies1974,Davies1976,GoriniFrigerioVerriKossakowskiSudarshan1978,BachFrohlichSigal2000, TrushechkinMerkliCresserAnders2022, OuyangSigal2026, kessing2026}).

Ultimately, we remark that the general framework of a theory of relaxation beyond the semigroup evolution is still lacking to date. In particular, it is clear that the investigation of conditions for relaxation outside the realm of quantum dynamical semigroups requires the introduction of novel techniques, which go beyond the sole analysis of the spectrum of the generator. In this regard, we mention that in recent years some works attempted to tackle this problem in the case of CP-divisible processes (\cite{ DiMeglio2026, yoshida2026, wolff2026, Menczel2026}), i.e. evolution maps obeying time-dependent GKLS master equations. For more general dynamics, including non-Markovian types, a comprehensive set of relaxation criteria remains to be developed. 

\section{Acknowledgements}

We are grateful to our many colleagues in the open quantum systems community for stimulating discussions over the years, and particularly to Ángel Rivas for many fruitful exchanges on the teaching of the subject. Special thanks go to the students and tutors of our Master's course on Open Quantum Systems at Ulm University, whose questions, feedback and enthusiasm have helped shape our pedagogical approach. In particular, we would like to thank Andrea Smirne, Ludovico Lami, Giovanni Spaventa and Rafael Wagner for their contributions to these teaching activities. Finally, we would also wish to thank Koenraad Audenaert for valuable assistance with several mathematical details.

\section{Declaration of AI use}

During the preparation and revision of this manuscript, the AI tools Claude and
ChatGPT were used to assist with the critical assessment of the mathematical
exposition, the refinement of proofs and pedagogical presentation, and the generation
of figures. The authors take full responsibility for the scientific accuracy and content
of the manuscript.

\bibliography{ref.bib}

\end{document}